\documentclass{article}

\PassOptionsToPackage{sort}{natbib}
\usepackage{iclr2027_conference,times}

\usepackage{amsmath,amsfonts,bm}

\def\eqref#1{equation~\ref{#1}}
\def\1{\bm{1}}

\DeclareMathAlphabet{\mathsfit}{\encodingdefault}{\sfdefault}{m}{sl}
\SetMathAlphabet{\mathsfit}{bold}{\encodingdefault}{\sfdefault}{bx}{n}

\usepackage{amsmath,amssymb,amsthm}
\usepackage{booktabs}
\usepackage{graphicx}
\usepackage[table]{xcolor}
\usepackage{multirow}
\usepackage{enumitem}
\usepackage{url}
\usepackage{hyperref}
\usepackage{threeparttable}

\title{Generalize or Remember? Rethinking Generative Recommendation from a Data-Centric Perspective}

\author{Yu Wang\textsuperscript{1}, Yonghui Yang\textsuperscript{2}, Le Wu\textsuperscript{1}, Pengyang Shao\textsuperscript{2}, Yunshan Ma\textsuperscript{3}, Richang Hong\textsuperscript{1} \\
\textsuperscript{1}Hefei University of Technology \\
\textsuperscript{2}National University of Singapore \\
\textsuperscript{3}Singapore Management University}

\iclrfinalcopy

\begin{document}

\maketitle
\lhead{Preprint}

\begin{abstract}
Modern generative recommendation (GR) is largely built around generalization: semantic IDs (SIDs) allow related items to share discrete tokens and transfer knowledge across items. Yet generalization alone is insufficient for recommendation: when interaction patterns recur across users, effectively reusing such recurring knowledge is equally important. This raises a key question: when should a generative recommender generalize, and when should it remember?
We revisit GR from a data-centric perspective by distinguishing interaction instances according to whether their target transitions are supported by recurring cross-user behaviors, yielding memory and generalization subsets. Our analysis shows that memory specialization improves performance on the memory subset at the cost of generalization and overall performance, while gradients from the two subsets frequently conflict. To address this trade-off, we propose \textbf{MemOPSD}, a memory-driven on-policy self-distillation framework. MemOPSD trains a memory-specialized teacher on recurring interactions and selectively transfers its knowledge only to memory samples while retaining the original GR objective on all training instances, strengthening memory without indiscriminately imposing memory-oriented supervision on generalization data. Since conventional distillation relies on fixed prefixes that differ from student-generated states at inference time, MemOPSD further performs on-policy distillation along student-generated SID trajectories, transferring memory knowledge at the states actually visited by the student. Extensive experiments on three benchmark datasets and four GR backbones demonstrate consistent improvements in overall and memory recommendation performance. The code is available at \url{https://github.com/wangyu0627/MemOPSD}.
\end{abstract}

\section{Introduction}

Generative recommendation (GR) approaches~\citep{2023-tiger, 2023-vqrec, 2024-letter} have recently emerged as a promising paradigm for next-item recommendation. Unlike conventional sequential recommendation (SR) methods~\citep{2018-sasrec, 2020-s3rec, 2022-duorec}, which represent each item with an independent ID embedding, SID-based GR encodes an item as a semantic ID (SID), i.e., an ordered tuple of discrete tokens drawn from a shared vocabulary. By allowing semantically related items to share SID tokens or prefixes, this representation facilitates knowledge transfer across items while reducing reliance on item-specific embedding tables. Recent studies~\citep{2026-memgengr, 2026-gr-text-gr, 2026-latte, 2025-onerec, 2026-omega} have explored improvements to SID construction, generative architectures, and optimization strategies. Shared semantic structures provide an inductive bias for generalization, allowing knowledge learned from observed items and interactions to transfer to related ones.

\begin{figure}[t]
\centering
\includegraphics[width=0.95\textwidth]{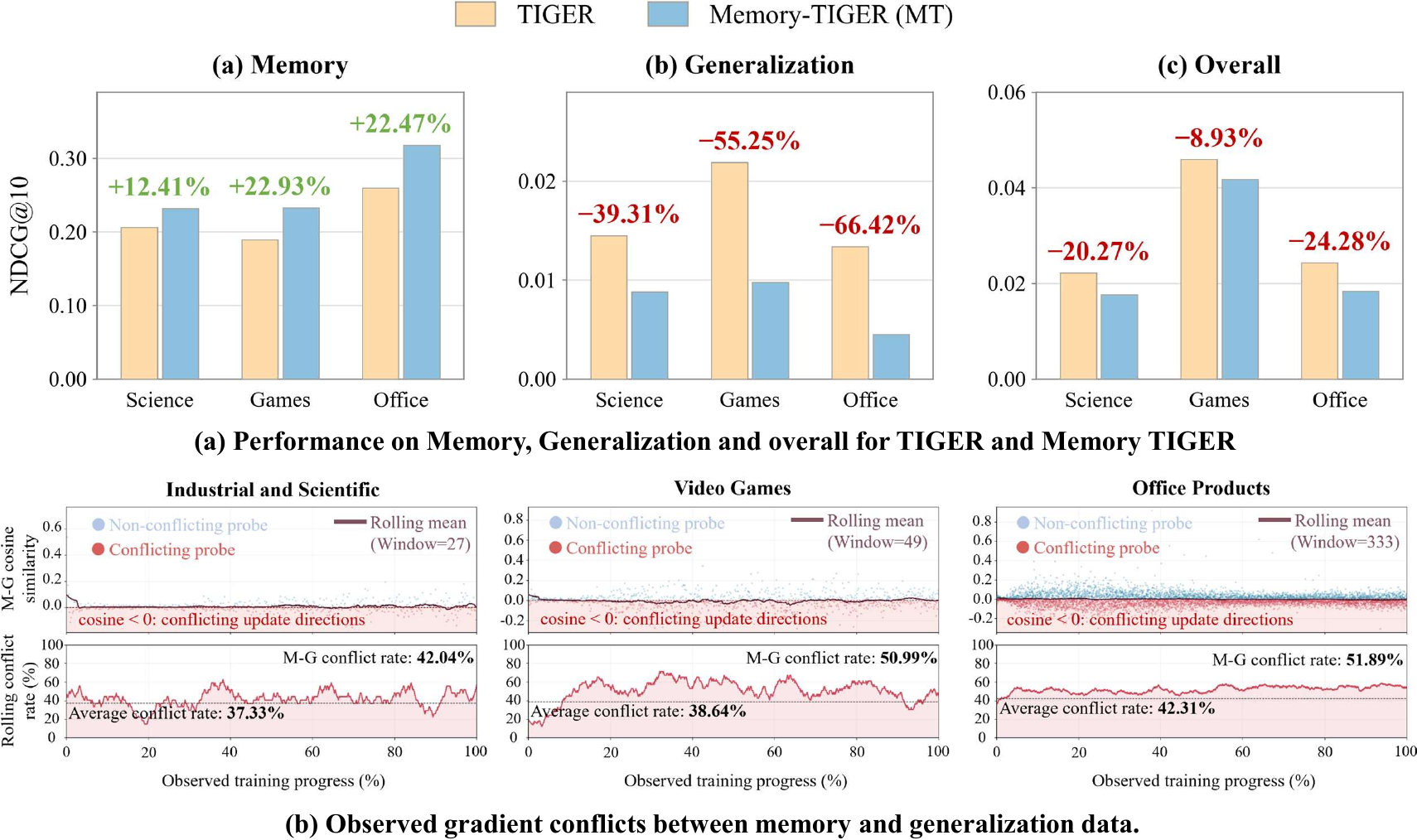}
\caption{\textbf{Memory specialization and gradient conflict analysis.} (a) NDCG@10 on the Memory and Generalization subsets and overall for TIGER~\citep{2023-tiger} trained on the full training set and Memory-TIGER (MT), an identically structured model trained exclusively on memory data. (b) Gradient conflicts between memory and generalization data during GR training (Appendix~\ref{app:conflict_case}).}
\label{fig:intro}
\vspace{-0.5cm}
\end{figure}

\textbf{However, semantic generalization is only one side of recommendation.} User interaction histories also contain recurring item transitions across users, where previously observed knowledge can be effectively reused~\citep{2026-lion}. We examine memory and generalization from a data-centric perspective by distinguishing instances according to recurring cross-user transitions. Specifically, an instance is labeled as memory data if the transition from its last observed item to its target item appears in another user's training history; otherwise, it belongs to the generalization subset (Fig.~\ref{fig:data_intro}). As shown in Fig.~\ref{fig:intro}(a), we compare TIGER trained on the full training set with Memory-TIGER (MT), an identically structured model trained exclusively on memory data. MT achieves higher NDCG@10 on the Memory subset across all three datasets, but lower performance on the Generalization subset and overall. These results reveal an opportunity to improve recommendation for recurring interactions through memory specialization, while also exposing its cost to generalization. This trade-off motivates selectively transferring the memory teacher's strengths while limiting the influence of its weaker generalization performance (Appendix~\ref{app:memory_specialization}).

Turning these observations into an effective learning strategy raises two key challenges. \textbf{First, memory enhancement must limit adverse effects on generalization.} Memory and generalization samples update the same model parameters, so strengthening recurring interaction knowledge may interfere with generalization learning. Fig.~\ref{fig:intro}(b) shows that gradients induced by the two subsets frequently point in conflicting directions. Together with the specialization trade-off in Fig.~\ref{fig:intro}(a), these gradient conflicts motivate restricting memory-teacher guidance to memory samples while retaining the original GR objective on all training instances. \textbf{Second, memory knowledge must be transferred under the autoregressive states visited by the student.} Conventional off-policy knowledge distillation (KD)~\citep{2014-kd, 2016-seq-kd} typically provides supervision under ground-truth or teacher-generated prefixes, whereas inference conditions on the student's own generated SID tokens. Early SID errors can therefore lead to prefix states poorly represented during distillation and affect subsequent token predictions.

To address these challenges, we propose MemOPSD, a memory-driven on-policy self-distillation framework for generative recommendation. Its key principle is to use recurring interaction evidence to determine which samples receive memory-specific supervision, and student-generated trajectories to determine where that supervision is applied during autoregressive generation. For the first challenge, we introduce \textbf{Selective Memory Specialization and Transfer}. We train a same-architecture teacher exclusively on memory data, allowing it to specialize in recurring interaction knowledge. During post-training, the teacher provides additional supervision only to memory samples, while the original GR objective is retained over the complete training set. For the second challenge, we introduce \textbf{on-policy SID self-distillation} as the transfer mechanism. The student samples complete SID trajectories from its current policy, and the frozen memory teacher provides token-level guidance conditioned on the same student-generated prefixes. Memory knowledge is thus transferred at autoregressive states visited by the student, reducing the mismatch between fixed-prefix supervision and student-generated prefixes.
Our main contributions are summarized as follows:
\begin{itemize}[leftmargin=*]
    \item We revisit generative recommendation from a data-centric perspective and analyze its behavior on memory and generalization data, identifying opportunities for memory enhancement and the trade-offs introduced by memory specialization.
    \item We propose MemOPSD, which combines selective memory specialization and transfer with on-policy SID self-distillation. The former determines where memory knowledge is learned and which samples receive additional supervision, while the latter transfers this knowledge along student-generated autoregressive trajectories.
    \item Extensive experiments on three benchmark datasets and multiple GR backbones demonstrate consistent improvements in memory and overall recommendation performance. Further analyses across data subsets, model scales, language-model families, and distillation configurations validate the effectiveness and generality of MemOPSD.
\end{itemize}

\section{Related Work}
\paragraph{Generative Recommendation}
Generative recommendation (GR)~\citep{2023-tiger, 2025-grid, 2025-etegrec, 2026-gr-survey} has recently emerged as a highly promising paradigm for next-item recommendation. GRs first tokenize items into discrete identifiers (e.g., semantic IDs) and then train a generative model to autoregressively produce the identifier of the next item. Early work such as P5~\citep{2022-p5} formulated recommendation as a language-generation task, whereas TIGER~\citep{2023-tiger} further introduced semantic-ID-based generative retrieval by quantizing item representations into sequences of codewords.
The first research line focuses on semantic-ID construction~\citep{2023-vqrec, 2024-letter, 2025-lladarec, 2026-r3vae, 2026-sidreasoner} and representation optimization~\citep{2025-irllrec, 2026-bloger, 2026-lsig}. VQ-Rec~\citep{2023-vqrec} maps textual item representations into discrete codes via product quantization, demonstrating the transferability of semantic encodings to recommendation. GRID~\citep{2025-grid} provides a unified implementation and evaluation of multiple SID tokenization methods, enabling systematic comparisons of quantization algorithms, encoders, and codebook configurations.
The second line of research focuses on the architecture~\citep{2024-hstu, 2026-flr, 2026-latte, 2024-lcrec} and optimization~\citep{2025-onerec, 2026-onereason, 2025-setrec} of generative recommenders. HSTU~\citep{2024-hstu} introduces a scalable sequential transduction architecture for high-cardinality user behaviors. OneRec~\citep{2025-onerec} further unifies retrieval and ranking through a MoE-based encoder-decoder, session-wise generation, and preference alignment. More recently, MemGen-GR~\citep{2026-memgengr} analyzes the memorization–generalization trade-off and adaptively ensembles ID-based and generative recommenders.

\paragraph{LLMs Post-Training and Distillation}
As a widely used pre-training method, supervised fine-tuning (SFT)~\citep{2025-sft-1, 2025-collm} applies maximum-likelihood learning to instruction–demonstration data, enabling stable instruction following and basic reasoning formats. However, Some studies \citep{2025-sft-2} indicates that SFT often memorizes training examples, leading to weak generalization to out-of-distribution settings, motivating reinforcement learning (RL)~\citep{2026-dapo, 2025-deepseek-r1, 2023-dpo}–based post-training for better domain generalization. Proximal policy optimization (PPO)~\citep{2017-ppo} improves a policy by maximizing expected reward while limiting drift from a reference model, and is effective for strengthening reasoning~\citep{2025-sft-1}. Building on this RL foundation, DPO~\citep{2023-dpo} learns from paired preferences, avoiding explicit reward modeling and in-policy rollouts as in PPO, which improves stability and efficiency. GRPO~\citep{2025-deepseek-r1} follows PPO's on-policy RL setting but computes group-wise relative advantages from multiple samples under the same prompt, which better supports reasoning-oriented optimization.
Beyond reinforcement learning and preference optimization, knowledge distillation (KD)~\citep{2014-kd, 2025-kd-survey, 2026-oprd, 2024-minillm} provides a complementary post-training paradigm for transferring capabilities from a stronger teacher to a student model. For autoregressive sequence models, sequence-level KD~\citep{2016-seq-kd} trains the student on teacher-generated sequences. With the rise of LLMs, conventional off-policy KD cannot align training with the student's inference distribution, motivating on-policy distillation over student-generated trajectories. GKD~\citep{2024-opd} generalizes this formulation with flexible divergence objectives and mixtures of on-policy and off-policy data. Rethinking OPD~\citep{2026-rethinkingopd} identifies compatible teacher--student reasoning patterns and novel teacher capabilities as key conditions, and proposes practical recipes for recovering failed training.

\section{Method}

\subsection{Problem Formulation}

Let $\mathcal{U}$ and $\mathcal{V}$ denote the user and item sets, respectively. For each user $u$, the chronological interaction sequence is $S_u=(v_1^u,\ldots,v_{T_u}^u)$. Each instance consists of a history $x_{u,t}=(v_1^u,\ldots,v_{t-1}^u)$ and a target item $y_{u,t}=v_t^u$. In generative recommendation, each item $v$ is represented by an $L$-token semantic ID (SID), $\mathbf{z}^v=(z_1^v,\ldots,z_L^v)$, which is generated autoregressively:
\begin{equation}
p_\theta(v\mid x)
=
\prod_{l=1}^{L}
p_\theta(z_l^v\mid x,\mathbf{z}_{<l}^v).
\end{equation}

Motivated by transition-based analyses of memory and generalization~\citep{2026-memgengr}, we distinguish interaction instances according to cross-user support for their final adjacent item transitions. Let $\mathcal{R}_{\mathrm{tr}}^{(-u)}$ contain all adjacent item transitions from the training histories of users other than $u$. An instance is labeled as memory if its final transition appears in this reference set:
\begin{equation}
m_{u,t}
=
\mathbb{I}\left[
(v_{t-1}^u,v_t^u)\in\mathcal{R}_{\mathrm{tr}}^{(-u)}
\right].
\end{equation}
The same criterion applies to training, validation, and test instances, with the reference sets constructed only from training histories. For the training set $\mathcal{D}$, instances with $m_{u,t}=1$ form $\mathcal{D}_{\mathrm{mem}}$, and the remainder form $\mathcal{D}_{\mathrm{gen}}$. This partition measures cross-user support for the final transition; the Generalization subset does not necessarily imply compositional or out-of-distribution generalization. The labels are used for training supervision and offline subset evaluation. Inference uses a single student model and does not require the target-dependent memory labels. Given a student $\theta_0$ trained on $\mathcal{D}$ and a same-architecture teacher $\phi$ trained on $\mathcal{D}_{\mathrm{mem}}$, our goal is to improve recommendation through selective memory distillation while retaining the backbone objective on the complete training set. MemOPSD first determines where memory knowledge should be learned and applied, and then transfers this knowledge along trajectories generated by the current student.

\subsection{Selective Memory Specialization and Transfer}

\begin{figure}[t]
\centering
\includegraphics[width=0.85\textwidth]{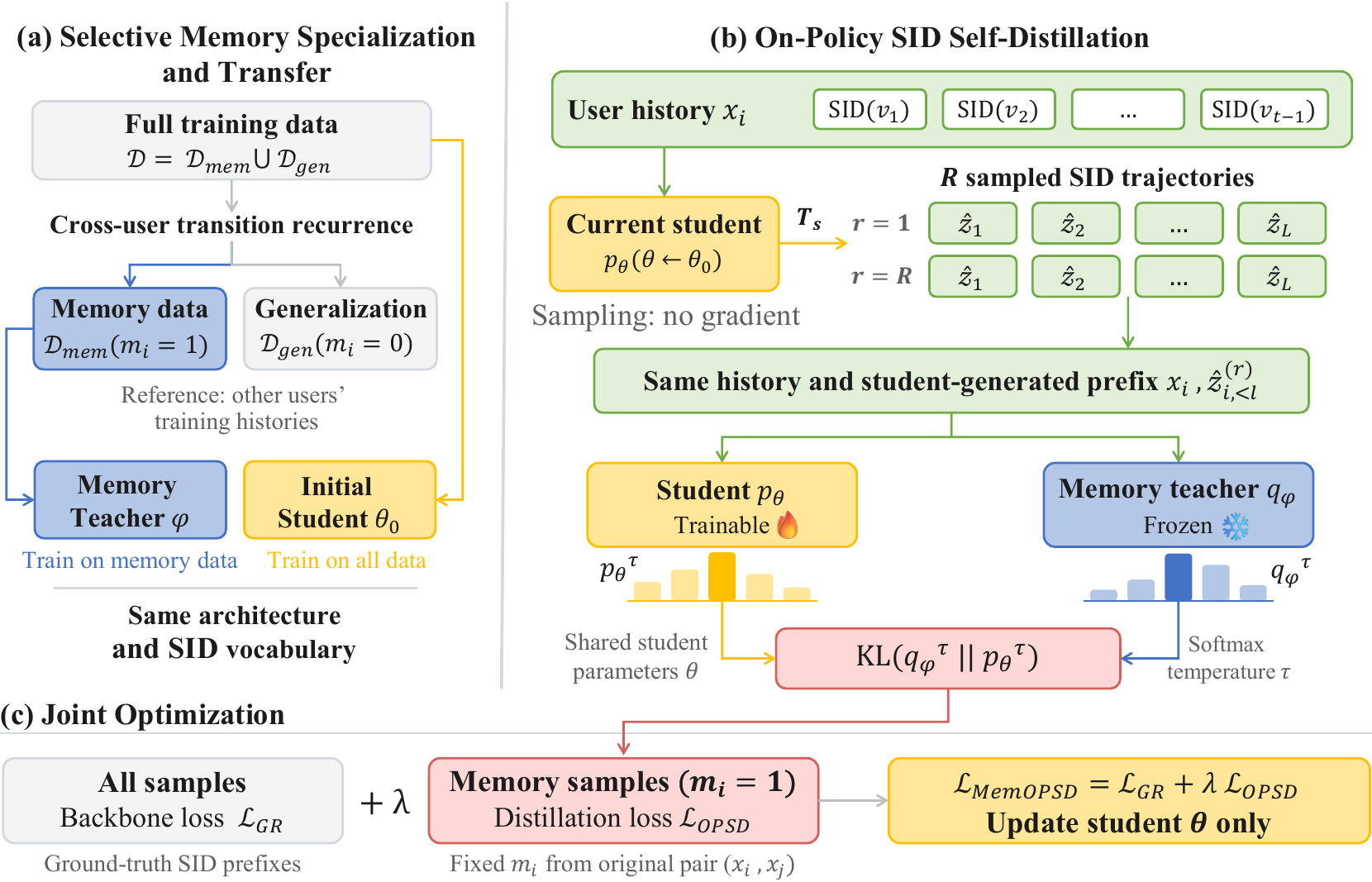}
\caption{\textbf{Overview of MemOPSD.} A memory-specialized teacher provides token-level guidance on student-generated SID prefixes. The student retains the backbone objective on all training samples and receives additional on-policy distillation only on memory samples.}
\label{fig:model}
\end{figure}

As illustrated in Fig.~\ref{fig:model}, we introduce selective memory specialization and transfer to determine the source and scope of memory supervision. A teacher trained on memory data specializes in recurring interaction patterns and provides additional supervision only to memory samples, while the student retains the backbone objective on the complete training set.

\textbf{Student Training and Memory Specialization.}
For a batch $\mathcal{B}$, let $\mathcal{L}_{\mathrm{GR}}(\mathcal{B})$ denote the original backbone's supervised training loss, preserving its target-token scope, normalization scheme, and auxiliary loss terms where applicable. Its token-level supervision is computed using ground-truth target SIDs and their prefixes. Given the complete training set $\mathcal{D}=\mathcal{D}_{\mathrm{mem}}\cup\mathcal{D}_{\mathrm{gen}}$, we train the student and the memory-specialized teacher by minimizing this objective on their respective training data. The student is trained on the complete dataset $\mathcal{D}$ to obtain the initial parameters $\theta_0$, allowing it to learn interaction patterns from both memory and generalization data. The teacher $\phi$ is trained exclusively on $\mathcal{D}_{\mathrm{mem}}$ to specialize in recurring interaction patterns.

The teacher and student use the same backbone architecture and SID vocabulary. We refer to knowledge transfer in this same-architecture teacher--student setting as self-distillation. The teacher is a memory-specialized counterpart of the student and remains frozen throughout post-training.

\textbf{Selective Knowledge Transfer.}
During post-training, we retain the original backbone's supervised objective on the complete training set and apply additional teacher supervision only to memory instances. Specifically, memory instances receive both GR supervision and distillation, whereas generalization instances receive only GR supervision. This design strengthens recurring interaction knowledge where cross-user support exists, while avoiding directly forcing generalization samples to match the memory teacher's distribution.

For an original training pair $(x_i,y_i)$, let $m_i$ denote its memory label under the criterion above. This label remains fixed across all sampled trajectories, regardless of their generated SID tokens. Thus, the scope of teacher supervision is determined by the observed training instance, while the prefixes at which knowledge is transferred are generated by the student, as described next.

\subsection{On-Policy SID Self-Distillation}

Fixed-prefix knowledge distillation conditions the student on ground-truth or teacher-generated SID prefixes, whereas the student relies on its own predictions during autoregressive inference. This discrepancy can expose the student to prefix states not covered by fixed-prefix distillation, allowing early SID errors to affect subsequent generation. To address this issue, we follow on-policy distillation~\citep{2024-opd} and transfer memory knowledge directly along trajectories sampled from the student's current rollout policy.

\textbf{Student Rollout.}
Using $i$ to index a context--target pair $(x_i,y_i)$, the student independently samples $R$ complete SID trajectories given the context $x_i$:
\begin{equation}
\hat{\mathbf{z}}_{i}^{(r)}
=
\left(
\hat z_{i,1}^{(r)},\ldots,\hat z_{i,L}^{(r)}
\right)
\sim \pi_{\theta,T_s}(\cdot\mid x_i),
\qquad r=1,\ldots,R,
\end{equation}
where $\pi_{\theta,T_s}$ denotes the autoregressive rollout policy induced by the student's temperature-scaled token distributions. Specifically, at generation step $l$, the next SID token is sampled as
\begin{equation}
\hat z_{i,l}^{(r)}
\sim
\operatorname{Cat}
\left[
\operatorname{Softmax}
\left(
\frac{
\mathbf{g}_{\theta}
\left(x_i,\hat{\mathbf{z}}_{i,<l}^{(r)}\right)
}{T_s}
\right)
\right],
\end{equation}
where $\mathbf{g}_{\theta}$ denotes the student logits and $T_s$ is the rollout temperature. The sampled token is appended to the current prefix, and this process repeats until all $L$ SID tokens are generated. The $R$ trajectories are sampled independently, although duplicate trajectories are allowed.

The rollout policy is determined by the current student parameters and therefore evolves as the student is updated. Here, on-policy refers to this temperature-scaled sampling policy. Training rollouts use stochastic sampling, while evaluation retains the backbone's original inference-time decoding procedure.

\textbf{Same-Prefix Teacher Guidance.}
The teacher does not generate additional SID sequences. Instead, we repeat each context $R$ times and use the student rollouts as teacher-forcing sequences. At each position $l$, both models predict the next token conditioned on the same student-generated prefix $\hat{\mathbf{z}}_{i,<l}^{(r)}$. Their softened distributions are defined as
\begin{equation}
q_{\phi}^{\tau}
\left(
\cdot\mid x_i,\hat{\mathbf{z}}_{i,<l}^{(r)}
\right)
=
\operatorname{Softmax}
\left(
\mathbf{g}_{\phi}
\left(x_i,\hat{\mathbf{z}}_{i,<l}^{(r)}\right)/\tau
\right),
\end{equation}
and
\begin{equation}
p_{\theta}^{\tau}
\left(
\cdot\mid x_i,\hat{\mathbf{z}}_{i,<l}^{(r)}
\right)
=
\operatorname{Softmax}
\left(
\mathbf{g}_{\theta}
\left(x_i,\hat{\mathbf{z}}_{i,<l}^{(r)}\right)/\tau
\right),
\end{equation}
where $\mathbf{g}_{\phi}$ and $\mathbf{g}_{\theta}$ denote the teacher and student logits, respectively, and $\tau$ is the distillation temperature. The rollout temperature $T_s$ controls trajectory sampling, whereas $\tau$ controls the distributions used for knowledge transfer. The teacher remains frozen and is evaluated without gradients, whereas the student performs a second forward pass with gradients enabled under the same sampled prefixes. We then minimize the token-wise discrepancy between the two distributions along the student-generated trajectories:
\begin{equation}
\mathcal{L}_{\mathrm{OPSD}}^{(i)}
=
\frac{\tau^{2}}{RL}
\sum_{r=1}^{R}
\sum_{l=1}^{L}
D_{\mathrm{KL}}
\left(
q_{\phi}^{\tau}
\left(\cdot\mid x_i,\hat{\mathbf{z}}_{i,<l}^{(r)}\right)
\,\middle\|\,
p_{\theta}^{\tau}
\left(\cdot\mid x_i,\hat{\mathbf{z}}_{i,<l}^{(r)}\right)
\right).
\end{equation}
Gradients are propagated only through the student distribution. By querying the teacher at states actually visited by the student, this objective narrows the train--inference distribution gap and mitigates error propagation in autoregressive SID generation.

\subsection{Joint Optimization}

During post-training, the student is optimized using the backbone objective on all training instances and additional on-policy distillation on memory instances. Using the fixed memory labels introduced above, the memory-selective distillation loss for a batch $\mathcal{B}$ is defined as
\begin{equation}
\mathcal{L}_{\mathrm{OPSD}}(\mathcal{B})
=
\frac{
\sum_{i\in\mathcal{B}}
m_i\,\mathcal{L}_{\mathrm{OPSD}}^{(i)}
}{
\max\!\left(1,\sum_{i\in\mathcal{B}}m_i\right)
}.
\label{eq:memory_selective_distillation}
\end{equation}
Here, $\mathcal{L}_{\mathrm{OPSD}}^{(i)}$ is the per-instance distillation loss, averaged over sampled trajectories and SID positions, while $\mathcal{L}_{\mathrm{OPSD}}(\mathcal{B})$ further averages over memory instances in the batch. The denominator also handles batches without memory instances, for which the distillation term is zero. The student is optimized using the joint objective:
\begin{equation}
\mathcal{L}_{\mathrm{MemOPSD}}(\mathcal{B})
=
\mathcal{L}_{\mathrm{GR}}(\mathcal{B})
+
\lambda\,\mathcal{L}_{\mathrm{OPSD}}(\mathcal{B}),
\label{eq:memopsd_objective}
\end{equation}
where the backbone loss has a fixed coefficient of $1$, and $\lambda$ controls the strength of memory distillation. GR supervision is computed using ground-truth target SIDs and their prefixes, whereas KL distillation is evaluated along prefixes sampled from the student's current rollout policy. \textbf{At shared prefixes, the effective target strengthens preference for the observed token while preserving the teacher’s relative preferences among alternatives (Appendix~\ref{app:memory-gradient}).} During optimization, only the student parameters are updated. The teacher remains frozen, and gradients are not propagated through the discrete trajectory sampling process. Memory instances receive both backbone supervision and teacher guidance, whereas generalization instances receive only backbone supervision. This design does not guarantee conflict-free optimization or unchanged generalization performance. \textbf{The time complexity analysis is provided in Appendix~\ref{app:time_complexity}.}

\section{Experiments}
In this section, we conduct extensive experiments and answer the following research questions:
\begin{itemize}[leftmargin=*]
\item \textbf{RQ1:} Does our proposed MemOPSD improve upon existing state-of-the-art recommenders across various experimental settings?
\item \textbf{RQ2:} Are the key components in our MemOPSD delivering the expected performance gains?
\item \textbf{RQ3:} How does MemOPSD affect SID branch probabilities and item ranking in a representative memory instance?
\item \textbf{RQ4:} How do different hyperparameters affect MemOPSD?
\end{itemize}

\subsection{Experiment Setup}
\subsubsection{\textbf{Datasets}}
We evaluate MemOPSD on public datasets from the Amazon Reviews 2023 collection~\citep{2026-memgengr}: Office Products, Video Games, and Industrial and Scientific. Appendix~\ref{app:datasets} provides details.

\subsubsection{\textbf{Baselines}}
We compare MemOPSD with representative ID-based and generative recommendation methods, and we further instantiate MemOPSD on top of four generative recommendation backbones. The full list of baselines and their implementation details are described in Appendix~\ref{app:baselines}.

\subsubsection{\textbf{Implementation Details}}
All models are implemented within the MemGen-GR~\citep{2026-memgengr} framework using consistent data preprocessing, sequence splitting, and evaluation protocols. We tune MemOPSD hyperparameters on the validation set and provide complete model and training configurations in Appendix~\ref{app:implementation}.

\begin{table}[t]
\centering
\caption{Overall recommendation performance on three Amazon Reviews 2023 datasets.}
\label{tab:main_results}
\resizebox{\textwidth}{!}{%
\begin{tabular}{ccccccccccccc}
\toprule
\multirow{2}{*}{Method} & \multicolumn{4}{c}{Industrial and Scientific} & \multicolumn{4}{c}{Video Games} & \multicolumn{4}{c}{Office Products} \\
\cmidrule(lr){2-5} \cmidrule(lr){6-9} \cmidrule(lr){10-13}
 & R@5 & R@10 & N@5 & N@10 & R@5 & R@10 & N@5 & N@10 & R@5 & R@10 & N@5 & N@10 \\
\midrule
\rowcolor{gray!12}\multicolumn{13}{c}{\textit{ID-based Recommendation}} \\
\midrule
SASRec (ICDM 18) & 0.0245 & 0.0385 & 0.0156 & 0.0201 & 0.0531 & 0.0841 & 0.0338 & 0.0437 & 0.0230 & 0.0338 & 0.0153 & 0.0188 \\
Bert4Rec (CIKM 19) & 0.0211 & 0.0338 & 0.0138 & 0.0178 & 0.0531 & 0.0827 & 0.0351 & 0.0446 & 0.0184 & 0.0273 & 0.0121 & 0.0149 \\
FDSA (IJCAI 19) & 0.0236 & 0.0360 & 0.0157 & 0.0197 & 0.0536 & 0.0831 & 0.0350 & 0.0445 & 0.0232 & 0.0332 & 0.0159 & 0.0191 \\
S3Rec (CIKM 20) & 0.0246 & 0.0385 & 0.0142 & 0.0187 & 0.0541 & 0.0865 & 0.0325 & 0.0430 & 0.0256 & 0.0376 & 0.0150 & 0.0189 \\
CL4SRec (ICDE 22) & 0.0211 & 0.0345 & 0.0136 & 0.0179 & 0.0528 & 0.0849 & 0.0338 & 0.0441 & 0.0225 & 0.0329 & 0.0148 & 0.0182 \\
\midrule
\rowcolor{gray!12}\multicolumn{13}{c}{\textit{Generative Recommendation}} \\
\midrule
HSTU (ICML 24) & \underline{0.0253} & \underline{0.0412} & 0.0140 & 0.0191 & \underline{0.0577} & \underline{0.0908} & 0.0330 & 0.0443 & \underline{0.0259} & \underline{0.0383} & 0.0152 & 0.0192 \\
RPG (KDD 25) & 0.0247 & 0.0371 & \underline{0.0167} & \underline{0.0207} & 0.0551 & 0.0897 & \underline{0.0361} & \underline{0.0466} & 0.0234 & 0.0321 & \underline{0.0168} & \underline{0.0197} \\
\midrule
TIGER (NeurIPS 23) & 0.0265 & 0.0429 & 0.0172 & 0.0224 & 0.0532 & 0.0860 & 0.0346 & 0.0452 & 0.0288 & 0.0419 & 0.0199 & 0.0241 \\
\rowcolor{green!10} \textbf{TIGER + MemOPSD} & \textbf{0.0285\textsuperscript{*}} & \textbf{0.0441\textsuperscript{*}} & \textbf{0.0183\textsuperscript{*}} & \textbf{0.0232\textsuperscript{*}} & \textbf{0.0579\textsuperscript{*}} & \textbf{0.0915\textsuperscript{*}} & \textbf{0.0377\textsuperscript{*}} & \textbf{0.0485\textsuperscript{*}} & \textbf{0.0299\textsuperscript{*}} & \textbf{0.0432\textsuperscript{*}} & \textbf{0.0208\textsuperscript{*}} & \textbf{0.0251\textsuperscript{*}} \\
\rowcolor{blue!8} \quad Improv. (\%) & +7.55\% & +2.80\% & +6.40\% & +3.57\% & +8.83\% & +6.40\% & +8.96\% & +7.30\% & +3.82\% & +3.10\% & +4.52\% & +4.15\% \\
\midrule
LETTER (CIKM 24) & 0.0274 & 0.0423 & 0.0177 & 0.0225 & 0.0534 & 0.0839 & 0.0350 & 0.0448 & 0.0292 & 0.0427 & 0.0203 & 0.0246 \\
\rowcolor{green!10} \textbf{LETTER + MemOPSD} & \textbf{0.0287\textsuperscript{*}} & \textbf{0.0441\textsuperscript{*}} & \textbf{0.0186\textsuperscript{*}} & \textbf{0.0236\textsuperscript{*}} & \textbf{0.0578\textsuperscript{*}} & \textbf{0.0895\textsuperscript{*}} & \textbf{0.0377\textsuperscript{*}} & \textbf{0.0480\textsuperscript{*}} & \textbf{0.0301\textsuperscript{*}} & \textbf{0.0433\textsuperscript{*}} & \textbf{0.0209\textsuperscript{*}} & \textbf{0.0252\textsuperscript{*}} \\
\rowcolor{blue!8} \quad Improv. (\%) & +4.74\% & +4.26\% & +5.08\% & +4.89\% & +8.24\% & +6.67\% & +7.71\% & +7.14\% & +3.08\% & +1.41\% & +2.96\% & +2.44\% \\
\midrule
CARE (WWW 26) & 0.0273 & 0.0426 & 0.0179 & 0.0228 & 0.0572 & 0.0894 & 0.0375 & 0.0478 & 0.0300 & 0.0433 & 0.0207 & 0.0250 \\
\rowcolor{green!10} \textbf{CARE + MemOPSD} & \textbf{0.0285\textsuperscript{*}} & \textbf{0.0451\textsuperscript{*}} & \textbf{0.0187\textsuperscript{*}} & \textbf{0.0240\textsuperscript{*}} & \textbf{0.0588\textsuperscript{*}} & \textbf{0.0918\textsuperscript{*}} & \textbf{0.0388\textsuperscript{*}} & \textbf{0.0493\textsuperscript{*}} & \textbf{0.0306\textsuperscript{*}} & \textbf{0.0439\textsuperscript{*}} & \textbf{0.0213\textsuperscript{*}} & \textbf{0.0255\textsuperscript{*}} \\
\rowcolor{blue!8} \quad Improv. (\%) & +4.40\% & +5.87\% & +4.47\% & +5.26\% & +2.80\% & +2.68\% & +3.47\% & +3.14\% & +2.00\% & +1.39\% & +2.90\% & +2.00\% \\
\midrule
LatentR3 (ICLR 26) & 0.0274 & 0.0423 & 0.0176 & 0.0224 & 0.0547 & 0.0868 & 0.0353 & 0.0456 & 0.0299 & 0.0432 & 0.0205 & 0.0248 \\
\rowcolor{green!10} \textbf{LatentR3 + MemOPSD} & \textbf{0.0285\textsuperscript{*}} & \textbf{0.0446\textsuperscript{*}} & \textbf{0.0186\textsuperscript{*}} & \textbf{0.0238\textsuperscript{*}} & \textbf{0.0591\textsuperscript{*}} & \textbf{0.0916\textsuperscript{*}} & \textbf{0.0385\textsuperscript{*}} & \textbf{0.0490\textsuperscript{*}} & \textbf{0.0307\textsuperscript{*}} & \textbf{0.0441\textsuperscript{*}} & \textbf{0.0213\textsuperscript{*}} & \textbf{0.0256\textsuperscript{*}} \\
\rowcolor{blue!8} \quad Improv. (\%) & +4.01\% & +5.44\% & +5.68\% & +6.25\% & +8.04\% & +5.53\% & +9.07\% & +7.46\% & +2.68\% & +2.08\% & +3.90\% & +3.23\% \\
\bottomrule
\end{tabular}%
}
\footnotesize The superscript \textsuperscript{*} indicates a statistically significant improvement ($p<0.05$). 
\vspace{-0.5cm}
\end{table}

\subsection{Performance Comparisons (RQ1)}
\subsubsection{Overall Performance}
Table~\ref{tab:main_results} shows the performance improvements of MemOPSD on three public datasets. We further discuss interesting observations in the results and provide possible explanations. All experimental results are averaged over five runs.

\begin{itemize}[leftmargin=*]
\item{\textbf{ID-based Recommendation.} ID-based methods generally underperform the evaluated SID-based generative backbones. For example, on Office Products, the best ID-based method achieves 0.0191 NDCG@10, whereas generative backbones achieve 0.0241--0.0250.}
\item{\textbf{Generative Recommendation.} By incorporating semantic representations and autoregressive generation, generative recommenders generally outperform ID-based methods. However, no backbone consistently dominates across all metrics. Their ability to exploit recurring interaction knowledge is examined through the memory and generalization subset results in Appendix~\ref{app:memory_enhancement}.}
\item{\textbf{Advantages of MemOPSD.} MemOPSD consistently improves the four generative backbones, with relative gains ranging from 1.39\% to 9.07\%. Improvements in both Recall and NDCG show that it enhances target-item retrieval and ranking quality. Its consistent gains across TIGER, LETTER, CARE, and LatentR3 demonstrate its effectiveness across the four evaluated GR backbones.}
\end{itemize}

\subsubsection{Memory Enhancement and Scaling Study}
We further evaluate memory and generalization performance in Appendix~\ref{app:memory_enhancement} and the effect of model size on MemOPSD in Appendix~\ref{app:scaling}.

\subsection{Ablation Study (RQ2)}
\subsubsection{Impact of key components}
In this section, we assess the impact of key components in MemOPSD and provide potential explanations in Table~\ref{tab:main_ablation}. The following model variants are evaluated:
\begin{itemize}[leftmargin=*]
    \item \textbf{MemOPSD w/o GR:} Removes the original backbone loss.
    \item \textbf{MemOPSD w/o OPSD:} Removes the KL distillation loss.
    \item \textbf{MemOPSD w/ KD:} Replaces student-generated prefixes with ground-truth SID prefixes while retaining the same memory-specialized teacher, distillation scope, and loss normalization.
\end{itemize}

\begin{table}[t]
\centering
\caption{Ablation study on three Amazon Reviews 2023 datasets.}
\label{tab:main_ablation}
\resizebox{\textwidth}{!}{%
\begin{tabular}{ccccccccccccc}
\toprule
\multirow{2}{*}{Method} & \multicolumn{4}{c}{Industrial and Scientific} & \multicolumn{4}{c}{Video Games} & \multicolumn{4}{c}{Office Products} \\
\cmidrule(lr){2-5} \cmidrule(lr){6-9} \cmidrule(lr){10-13}
 & R@5 & R@10 & N@5 & N@10 & R@5 & R@10 & N@5 & N@10 & R@5 & R@10 & N@5 & N@10 \\
\midrule
TIGER (NeurIPS 23) & 0.0265 & 0.0429 & 0.0172 & 0.0224 & 0.0532 & 0.0860 & 0.0346 & 0.0452 & 0.0288 & \underline{0.0419} & 0.0199 & 0.0241 \\
TIGER w/o GR & 0.0257 & 0.0409 & 0.0166 & 0.0215 & \underline{0.0557} & \underline{0.0871} & \underline{0.0361} & \underline{0.0462} & 0.0277 & 0.0408 & 0.0191 & 0.0230 \\
TIGER w/o OPSD & \underline{0.0278} & \underline{0.0435} & 0.0177 & 0.0226 & 0.0538 & 0.0865 & 0.0351 & 0.0456 & \underline{0.0290} & 0.0418 & \underline{0.0200} & \underline{0.0242} \\
TIGER w/ KD & \underline{0.0278} & \underline{0.0435} & \underline{0.0179} & \underline{0.0229} & 0.0542 & 0.0865 & 0.0354 & 0.0458 & 0.0287 & \underline{0.0419} & 0.0199 & 0.0241 \\
\rowcolor{green!10} \textbf{TIGER + MemOPSD} & \textbf{0.0285\textsuperscript{*}} & \textbf{0.0441\textsuperscript{*}} & \textbf{0.0183\textsuperscript{*}} & \textbf{0.0232\textsuperscript{*}} & \textbf{0.0579\textsuperscript{*}} & \textbf{0.0915\textsuperscript{*}} & \textbf{0.0377\textsuperscript{*}} & \textbf{0.0485\textsuperscript{*}} & \textbf{0.0299\textsuperscript{*}} & \textbf{0.0432\textsuperscript{*}} & \textbf{0.0208\textsuperscript{*}} & \textbf{0.0251\textsuperscript{*}} \\
\midrule
LETTER (CIKM 24) & 0.0274 & 0.0423 & 0.0177 & 0.0225 & 0.0534 & 0.0839 & 0.0350 & 0.0448 & 0.0292 & 0.0427 & 0.0203 & 0.0246 \\
LETTER w/o GR & 0.0274 & 0.0424 & 0.0178 & 0.0227 & 0.0551 & 0.0847 & 0.0359 & 0.0454 & 0.0280 & 0.0410 & 0.0197 & 0.0236 \\
LETTER w/o OPSD & \underline{0.0281} & \underline{0.0438} & \underline{0.0183} & \underline{0.0233} & \underline{0.0567} & \underline{0.0880} & \underline{0.0369} & \underline{0.0468} & \underline{0.0295} & \underline{0.0428} & \underline{0.0205} & \underline{0.0247} \\
LETTER w/ KD & 0.0278 & 0.0436 & 0.0181 & 0.0230 & 0.0560 & 0.0876 & 0.0365 & 0.0467 & 0.0294 & 0.0426 & 0.0203 & 0.0246 \\
\rowcolor{green!10} \textbf{LETTER + MemOPSD} & \textbf{0.0287\textsuperscript{*}} & \textbf{0.0441\textsuperscript{*}} & \textbf{0.0186\textsuperscript{*}} & \textbf{0.0236\textsuperscript{*}} & \textbf{0.0578\textsuperscript{*}} & \textbf{0.0895\textsuperscript{*}} & \textbf{0.0377\textsuperscript{*}} & \textbf{0.0480\textsuperscript{*}} & \textbf{0.0301\textsuperscript{*}} & \textbf{0.0433\textsuperscript{*}} & \textbf{0.0209\textsuperscript{*}} & \textbf{0.0252\textsuperscript{*}} \\
\midrule
CARE (WWW 26) & 0.0273 & 0.0426 & 0.0179 & 0.0228 & 0.0572 & 0.0894 & \underline{0.0375} & 0.0478 & \underline{0.0300} & \underline{0.0433} & \underline{0.0207} & \underline{0.0250} \\
CARE w/o GR & 0.0263 & 0.0426 & 0.0172 & 0.0225 & 0.0571 & 0.0888 & 0.0374 & 0.0476 & 0.0288 & 0.0416 & 0.0195 & 0.0243 \\
CARE w/o OPSD & \underline{0.0283} & \underline{0.0441} & \underline{0.0186} & \underline{0.0237} & \underline{0.0573} & \underline{0.0895} & \underline{0.0375} & \underline{0.0479} & \underline{0.0300} & 0.0431 & \underline{0.0207} & 0.0248 \\
CARE w/ KD & 0.0268 & 0.0420 & 0.0175 & 0.0224 & 0.0567 & 0.0891 & 0.0371 & 0.0475 & 0.0298 & 0.0428 & 0.0205 & 0.0247 \\
\rowcolor{green!10} \textbf{CARE + MemOPSD} & \textbf{0.0285\textsuperscript{*}} & \textbf{0.0451\textsuperscript{*}} & \textbf{0.0187\textsuperscript{*}} & \textbf{0.0240\textsuperscript{*}} & \textbf{0.0588\textsuperscript{*}} & \textbf{0.0918\textsuperscript{*}} & \textbf{0.0388\textsuperscript{*}} & \textbf{0.0493\textsuperscript{*}} & \textbf{0.0306\textsuperscript{*}} & \textbf{0.0439\textsuperscript{*}} & \textbf{0.0213\textsuperscript{*}} & \textbf{0.0255\textsuperscript{*}} \\
\midrule
LatentR3 (ICLR 26) & 0.0274 & 0.0423 & 0.0176 & 0.0224 & 0.0547 & 0.0868 & 0.0353 & 0.0456 & \underline{0.0299} & \underline{0.0432} & 0.0205 & 0.0248 \\
LatentR3 w/o GR & 0.0267 & 0.0415 & 0.0173 & 0.0221 & 0.0565 & 0.0873 & 0.0369 & 0.0468 & 0.0287 & 0.0418 & 0.0198 & 0.0240 \\
LatentR3 w/o OPSD & 0.0277 & 0.0435 & 0.0178 & 0.0230 & 0.0565 & 0.0893 & 0.0365 & 0.0470 & \underline{0.0299} & \underline{0.0432} & \underline{0.0206} & \underline{0.0249} \\
LatentR3 w/ KD & \underline{0.0279} & \underline{0.0438} & \underline{0.0180} & \underline{0.0232} & \underline{0.0575} & \underline{0.0895} & \underline{0.0373} & \underline{0.0475} & 0.0297 & 0.0431 & 0.0204 & 0.0247 \\
\rowcolor{green!10} \textbf{LatentR3 + MemOPSD} & \textbf{0.0285\textsuperscript{*}} & \textbf{0.0446\textsuperscript{*}} & \textbf{0.0186\textsuperscript{*}} & \textbf{0.0238\textsuperscript{*}} & \textbf{0.0591\textsuperscript{*}} & \textbf{0.0916\textsuperscript{*}} & \textbf{0.0385\textsuperscript{*}} & \textbf{0.0490\textsuperscript{*}} & \textbf{0.0307\textsuperscript{*}} & \textbf{0.0441\textsuperscript{*}} & \textbf{0.0213\textsuperscript{*}} & \textbf{0.0256\textsuperscript{*}} \\
\bottomrule
\end{tabular}%
}
\vspace{-0.5cm}
\end{table}

First, removing the backbone loss consistently reduces performance. On Office Products, NDCG@10 decreases by 4.71\%--8.37\%, highlighting the importance of retaining the backbone's original objective during distillation. Second, removing the KL distillation loss reduces NDCG@10 across all four backbones on Video Games and Office Products by 2.50\%--5.98\% and 1.98\%--3.59\%, respectively, demonstrating the benefit of teacher supervision beyond the backbone objective alone. Third, replacing on-policy self-distillation with ground-truth-prefix KD generally reduces performance and can even underperform the original backbone. For example, on Industrial and Scientific, CARE achieves an NDCG@10 of 0.0224 with ground-truth-prefix KD, compared with 0.0228 for the original backbone and 0.0240 with MemOPSD. This comparison supports the effectiveness of on-policy SID self-distillation over ground-truth-prefix KD under the evaluated settings. \textbf{Overall, retaining the backbone objective and incorporating on-policy KL distillation jointly contribute to the effectiveness of MemOPSD.}

\subsubsection{Additional Ablation Studies}
We further examine teacher training data and distillation scope in Appendix~\ref{app:distillation_configurations}, and evaluate different language model families and parameter scales in Appendix~\ref{app:language_backbones}.

\subsection{Case Study (RQ3)}
\begin{figure}[t]
\centering
\includegraphics[width=0.85\textwidth]{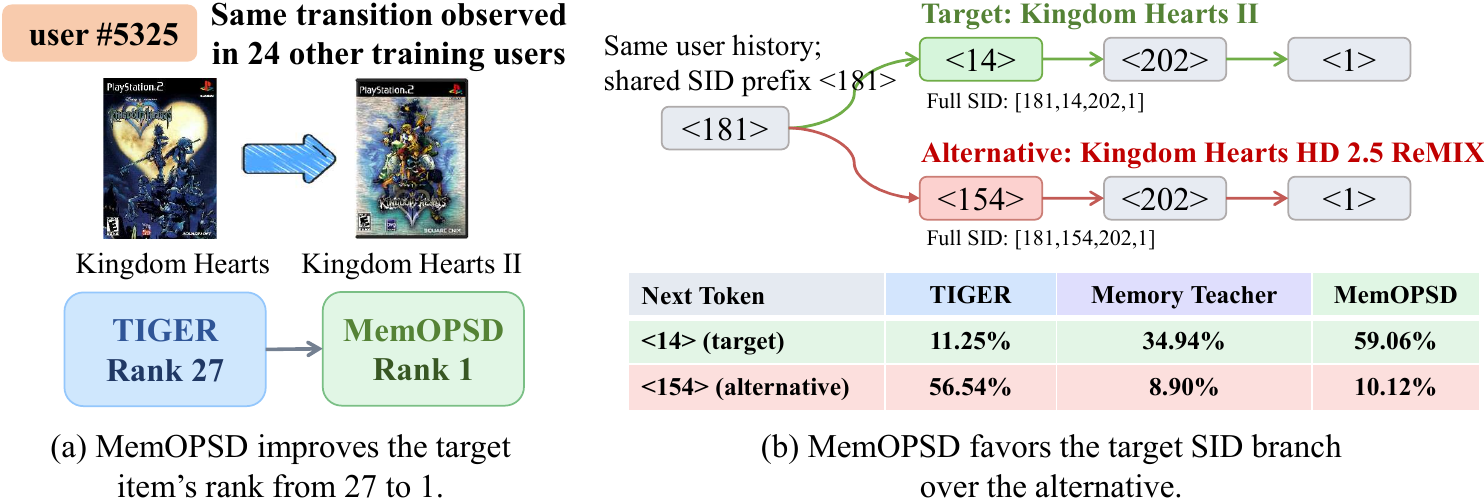}
\caption{\textbf{Case study on Video Games.}}
\label{fig:case_study}
\vspace{-0.5cm}
\end{figure}

Fig.~\ref{fig:case_study} examines a memory instance from Video Games (sample \#5325). The user's last interaction is \textit{Kingdom Hearts}, and the target next item is \textit{Kingdom Hearts II}. The same adjacent transition appears in the training sequences of 24 other users, providing evidence of a recurring interaction pattern. TIGER ranks the target item 27th, whereas MemOPSD raises it to 1st. Under the same user history and SID prefix $\langle181\rangle$, the target and the alternative item, \textit{Kingdom Hearts HD 2.5 ReMIX}, diverge at the next tokens $\langle14\rangle$ and $\langle154\rangle$, respectively. TIGER assigns probabilities of 11.25\% and 56.54\% to these two branches, while the memory-specialized teacher favors the target with probabilities of 34.94\% and 8.90\%. MemOPSD increases the target-branch probability to 59.06\% and reduces the alternative-branch probability to 10.12\%. The inspected stochastic rollout still selects the alternative branch, so the observed gains concern conditional probabilities and ranking. \textbf{Overall, this case illustrates how memory-guided on-policy distillation can help distinguish related items at an early SID branch and improve recommendation for recurring interaction patterns.} In addition, Appendix~\ref{app:conflict_case} provides a case study of memory--generalization gradient conflicts during MemOPSD post-training and their association with recommendation performance.

\subsection{Hyperparameter Sensitivity (RQ4)}
\begin{figure}[h!]
\centering
\includegraphics[width=\textwidth]{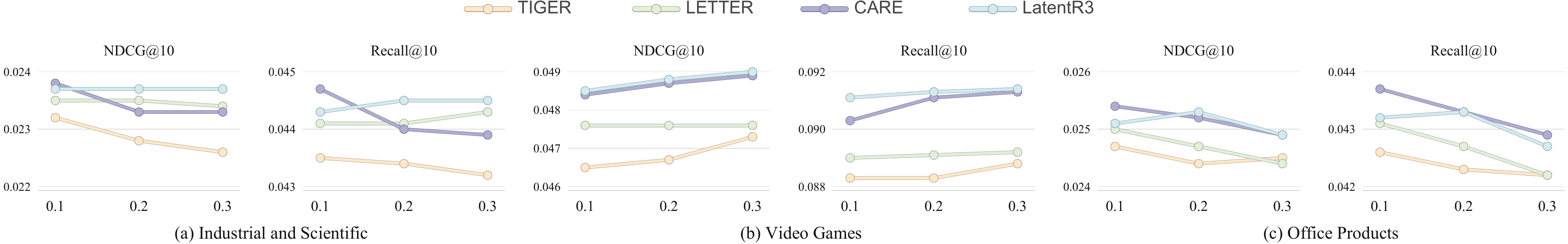}
\caption{Effect of the distillation weight $\lambda$ on recommendation performance across all datasets.}
\label{fig:opd_weight}
\vspace{-0.2cm}
\end{figure}

\begin{figure}[h!]
\centering
\includegraphics[width=\textwidth]{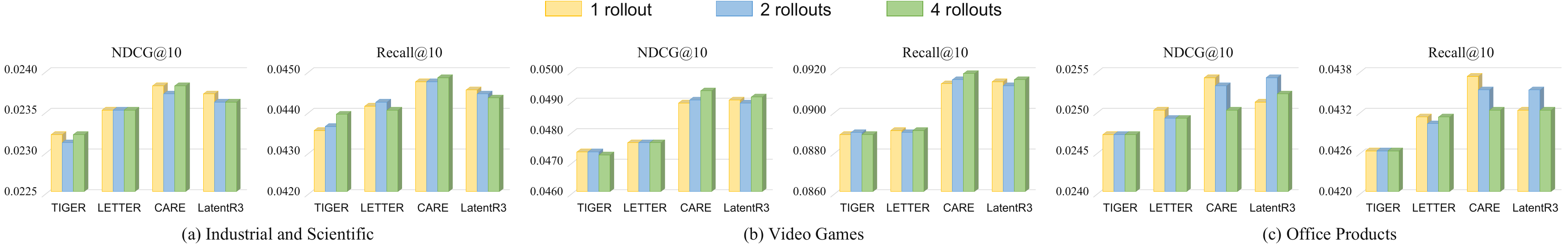}
\caption{Effect of the rollout count $R$ on recommendation performance across all datasets.}
\label{fig:num_rollout}
\vspace{-0.3cm}
\end{figure}

We investigatethe distillation weight $\lambda\in\{0.1,0.2,0.3\}$ and rollout count $R\in\{1,2,4\}$. Fig.~\ref{fig:opd_weight} shows that increasing $\lambda$ generally benefits TIGER, CARE, and LatentR3 on Video Games, while LETTER changes little. Smaller weights generally favor TIGER, LETTER, and CARE on Industrial and Scientific and Office Products. LatentR3 remains relatively stable on Industrial and Scientific and typically performs best at $\lambda=0.2$ on Office Products. Fig.~\ref{fig:num_rollout} shows that increasing the rollout count does not consistently improve performance. CARE benefits from additional rollouts on Video Games, while LatentR3 performs best with $R=1$ on Industrial and Scientific. For TIGER on Industrial and Scientific, $R=1$ and $R=4$ yield the same NDCG@10, while $R=4$ achieves higher Recall@10. On Office Products, the preferred count varies across backbones and metrics.
\textbf{The best hyperparameter settings selected on the validation set are reported in Table~\ref{tab:best_hyperparameters}.}

\section{Conclusion}
We revisit generative recommendation from a data-centric perspective, distinguishing memory and generalization instances by cross-user recurrence of target transitions. Motivated by their distinct learning behaviors, \textbf{MemOPSD} applies on-policy self-distillation from a memory-specialized teacher along student-generated SID trajectories only to memory samples, retaining the backbone objective on all samples. Experiments on three datasets and four GR backbones show consistent overall and memory improvements while largely preserving generalization performance.

\bibliography{ref}
\bibliographystyle{iclr2027_conference}

\appendix
\clearpage

\begin{center}
    {\Large\bfseries Appendix}
\end{center}

\section{Memory--Generalization Data Partition}
\label{app:data_partition}

\begin{figure}[!h]
\centering
\includegraphics[width=0.5\textwidth]{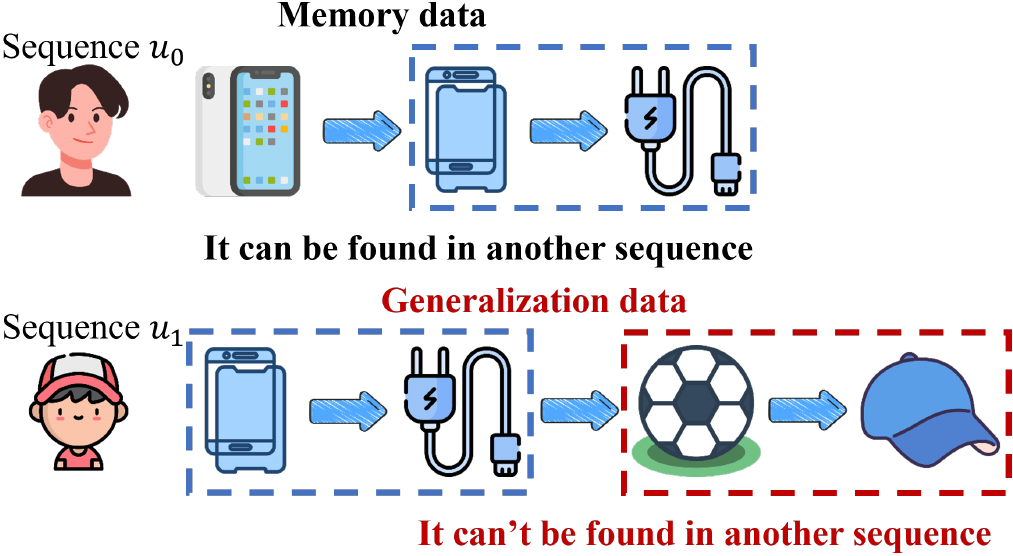}
\caption{\textbf{Illustration of the memory--generalization data partition.}}
\label{fig:data_intro}
\end{figure}

For each user's chronological interaction sequence, we reserve the last interaction for testing, the second-to-last for validation, and the remaining interactions for training. We then classify each instance by its final adjacent transition, from the last history item to the target: it belongs to the \textbf{memory subset} if the same ordered item pair appears in another user's training sequence, and to the \textbf{generalization subset} otherwise. As illustrated in Fig.~\ref{fig:data_intro}, a phone-to-charger transition found in another user's training sequence is classified as memory data, whereas a football-to-cap transition absent from other users' training sequences is classified as generalization data.

\section{Memory Teacher Diagnostics}
\label{app:memory_specialization}

\paragraph{Evaluation setup.}
We compare standard TIGER trained on the full training set with Memory-TIGER (MT), a same-architecture model trained exclusively on memory data. Both models are evaluated on the same full test sets using identical subset labels, SID mappings, and decoding settings. All comparisons in this section use paired diagnostic predictions on the same test instances. The TIGER scores in this diagnostic evaluation differ slightly from those reported in Table~\ref{tab:memory_test}; the differences between TIGER and MT reported here are computed within the diagnostic evaluation.

\paragraph{Specialization trade-off.}
As shown in Fig.~\ref{fig:intro}(a), memory specialization improves NDCG@10 on the Memory subset but reduces Generalization and Overall performance across all three datasets. This comparison motivates selective transfer of the memory teacher's strengths, rather than uniform imitation across all training instances.

\begin{figure}[!h]
\centering
\includegraphics[width=0.8\textwidth]{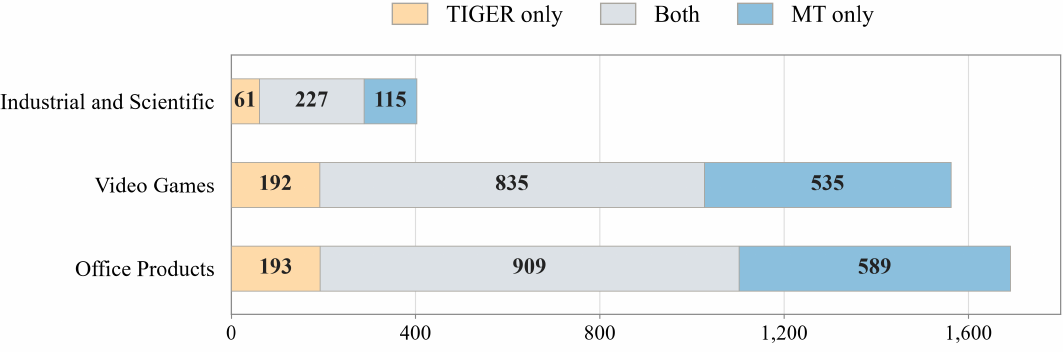}
\caption{Overlap of distinct memory target items successfully retrieved at Top-10. A target item is counted once per model if it is correctly retrieved for at least one Memory test instance. Each bar partitions the union of the two models' hit-item sets into targets hit by TIGER only, both models, and Memory-TIGER (MT) only.}
\label{fig:memory_item_overlap}
\end{figure}

\paragraph{Differences in retrieved target items.}
We compare the distinct memory target items successfully retrieved by each model. A target item is counted once if it is ranked within the Top-10 predictions for at least one Memory test instance in which it is the ground-truth next item. Fig.~\ref{fig:memory_item_overlap} partitions the union of the two models' hit-item sets into targets hit by TIGER only, both models, and MT only. MT-only targets outnumber TIGER-only targets across all datasets, indicating that MT successfully retrieves a larger set of distinct memory target items. Nevertheless, both models have exclusive hits, so neither hit-item set contains the other. This analysis characterizes differences in target-item coverage; shared hits do not necessarily correspond to the same successfully predicted test instances.

\section{Theoretical Analysis}
\label{app:memory-gradient}

We analyze mean token-level cross-entropy (CE) with unit temperature and fixed token counts. Let $b=|B|$, $n_M=\sum_i m_i>0$, and $\rho=n_M/b$. Denote ground-truth and sampled-prefix states by $s^*_{it}$ and $\hat s_{irl}$, each including the history, and the target-token one-hot vector by $e_{y_{it}}$. CE covers $K$ positions and distillation covers $L$ SID positions; for TIGER, $K=L+1$ includes EOS. The teacher and sampled trajectories are fixed during differentiation.

\paragraph{Parameter gradient.}
Let $J_\theta(s)=\partial g_\theta(s)/\partial\theta$, and abbreviate the next-token distribution at $s$ as $p_\theta(s)$. The logit gradients of CE and temperature-scaled KL are $p-e_y$ and $\tau(p^\tau-q^\tau)$, respectively. The chain rule gives:
\begin{equation}
\begin{aligned}
\nabla_\theta\mathcal L_{\mathrm{MemOPSD}}
={}&\frac{1}{bK}\sum_{i,t}J_\theta(s^*_{it})^\top
\bigl[p_\theta(s^*_{it})-e_{y_{it}}\bigr]\\
&+\frac{\lambda\tau}{n_MRL}\sum_i m_i\sum_{r,l}
J_\theta(\hat s_{irl})^\top
\bigl[p_\theta^\tau(\hat s_{irl})
-q_\phi^\tau(\hat s_{irl})\bigr].
\end{aligned}
\label{eq:onepage-parameter-gradient}
\end{equation}
Thus, distillation adds a teacher-dependent correction at student-visited memory states, whereas CE retains supervision at ground-truth states. Their Jacobians generally differ. For $n_M=0$, the KD term is zero; backbone auxiliary losses contribute their own gradients.

\paragraph{An effective target at shared prefixes.}
Set $\tau=1$, as in our experiments, and assume deterministic forward passes. For one memory instance, consider a ground-truth SID prefix visited by $N_l$ of the $R$ rollouts. Write $\hat a_l=N_l/R$ and suppress the state in $p,q$. Its CE and KD coefficients satisfy:
\begin{equation}
\alpha=\frac{1}{bK},\qquad
\beta=\frac{\lambda N_l}{n_MRL},\qquad
c=\frac{\beta}{\alpha}
=\frac{\lambda K}{\rho L}\hat a_l.
\label{eq:onepage-effective-weight}
\end{equation}
The corresponding local contribution can be rewritten exactly as:
\begin{equation}
\begin{aligned}
\ell_s
&=\alpha H(e_y,p)+\beta D_{\mathrm{KL}}(q\Vert p)
=(\alpha+\beta)H(t,p)+C,\\
t&=\frac{e_y+cq}{1+c},\qquad
\nabla_g\ell_s=(\alpha+\beta)(p-t),
\end{aligned}
\label{eq:onepage-effective-target}
\end{equation}
where $H$ denotes cross-entropy and $C$ is independent of $p$. MemOPSD therefore combines the observed label with the memory teacher's distribution, with a relative weight determined by memory normalization and prefix visitation rather than by $\lambda$ alone.

\paragraph{Label anchoring and teacher structure.}
If this conditional distribution is optimized independently on the probability simplex, its optimum is $p^*=t$. For $c>0$ and positive teacher probabilities, this implies:
\begin{equation}
p_y^*-q_y=\frac{1-q_y}{1+c}\geq0,
\qquad
\frac{p_u^*}{p_v^*}=\frac{q_u}{q_v}
\quad(u,v\neq y).
\label{eq:onepage-optimum-properties}
\end{equation}
Hence, the local optimum can assign more probability to the correct token than the teacher while retaining the teacher's relative preferences among alternatives. Merely rescaling CE does not encode these teacher-dependent preferences. Moreover,
\begin{equation}
p_y^*-p_v^*=\frac{1+c(q_y-q_v)}{1+c}.
\label{eq:onepage-teacher-correction}
\end{equation}
Even when the teacher prefers a rival ($q_v>q_y$), the effective target still favors the observed token whenever $c<1/(q_v-q_y)$. Retaining CE therefore permits correction of teacher preferences instead of unrestricted imitation. \textbf{Overall, this analysis highlights advantage in selectively transferring memory knowledge at student-visited states while retaining ground-truth supervision, which can counteract incorrect teacher preferences at shared prefixes.}

\section{Time complexity analysis}
\label{app:time_complexity}

We analyze model computation after SID construction and memory labeling. Let $N=|\mathcal{D}|$, $N_{\mathrm{mem}}=|\mathcal{D}_{\mathrm{mem}}|\leq N$, $n$ be the maximum encoder input length in tokens, $L$ the SID length, and $R$ the rollout count. Model width, depth, token-vocabulary size, and auxiliary tokens per SID position are fixed.

\textbf{SFT Model Training.}
Here, SFT refers to initial student and teacher training using the corresponding backbone objective $\mathcal{L}_{\mathrm{GR}}$.
With dense attention, teacher forcing and backpropagation cost $\mathcal{O}(n^2+nL+L^2)$ per instance. Training the student and memory-specialized teacher for $E_s$ and $E_t$ epochs, respectively,
\begin{equation}
T_{\mathrm{SFT}}
=\mathcal{O}\!\left((E_sN+E_tN_{\mathrm{mem}})(n^2+nL+L^2)\right).
\label{eq:complexity_sft}
\end{equation}

\textbf{MemOPSD Training.}
Each instance incurs GR supervision, $R$ student rollouts, and same-prefix student/teacher passes. The implementation recomputes decoder prefixes without a key--value cache, yielding cubic dependence on $L$. Memory masking occurs after full-batch computation, so cost scales with $N$, not $N_{\mathrm{mem}}$. Over $E_p$ post-training epochs,
\begin{equation}
T_{\mathrm{MemOPSD}}
=\mathcal{O}\!\left(E_pNR(n^2+nL^2+L^3)\right).
\label{eq:complexity_post_training}
\end{equation}
For bounded $n$ and $L$, each post-training epoch costs $\mathcal{O}(NR)$, and the full schedule costs $\mathcal{O}(E_sN+E_tN_{\mathrm{mem}}+E_pNR)$, hence $\mathcal{O}(N)$ for fixed epoch counts and $R$. Reusing a student checkpoint avoids repeating its SFT cost.

\textbf{Inference.}
Only the optimized student is used, with unchanged architecture and decoding procedure; inference complexity therefore matches the backbone.

\textbf{Empirical Runtime.}
Table~\ref{tab:training_runtime} reports per-epoch times and stage totals calculated from the corresponding epoch counts. The selected $R=1$ MemOPSD runs require 5--26 post-training epochs, compared with 108--300 epochs for student SFT. Teacher training time is excluded from this comparison. \textbf{Overall, MemOPSD preserves linear training complexity in the dataset size under fixed model dimensions, sequence lengths, epoch counts, and rollout count, without increasing inference complexity. In the reported $R=1$ runs, the post-training stage takes less time than initial student training; this comparison excludes teacher training.}

\begin{table}[!h]
\centering
\caption{Runtime of initial student training and MemOPSD post-training.}
\label{tab:training_runtime}
\resizebox{0.82\textwidth}{!}{%
\begin{tabular}{cccccccc}
\toprule
\multirow{2}{*}{Dataset} & \multirow{2}{*}{Backbone}
& \multicolumn{3}{c}{SFT}
& \multicolumn{3}{c}{MemOPSD ($R=1$)} \\
\cmidrule(lr){3-5}\cmidrule(lr){6-8}
& & s/epoch & Epochs & Total (min)
& s/epoch & Epochs & Total (min) \\
\midrule
\multirow{4}{*}{\shortstack{Industrial\\and Scientific}}
& TIGER    & 29 & 108 & 52  & 82  & 15 & 21 \\
& LETTER   & 28 & 144 & 67  & 81  & 8  & 11 \\
& CARE     & 33 & 116 & 64  & 85  & 5  & 7  \\
& LatentR3 & 43 & 140 & 100 & 125 & 10 & 21 \\
\midrule
\multirow{4}{*}{\shortstack{Video\\Games}}
& TIGER    & 60 & 128 & 128 & 242 & 9  & 36  \\
& LETTER   & 58 & 120 & 116 & 241 & 21 & 84  \\
& CARE     & 67 & 166 & 185 & 254 & 9  & 38  \\
& LatentR3 & 89 & 155 & 230 & 253 & 26 & 110 \\
\midrule
\multirow{4}{*}{\shortstack{Office\\Products}}
& TIGER    & 125 & 300 & 625 & 354 & 15 & 89  \\
& LETTER   & 123 & 300 & 615 & 349 & 10 & 58  \\
& CARE     & 144 & 300 & 720 & 369 & 25 & 154 \\
& LatentR3 & 187 & 300 & 935 & 548 & 10 & 91  \\
\bottomrule
\end{tabular}%
}
\end{table}

\section{Details of Experiment Setup}
\label{app:experiment_setup}

\subsection{Datasets}
\label{app:datasets}

We conduct experiments on three public datasets from the Amazon Reviews 2023 collection~\citep{2026-memgengr}, including Office Products (Office), Video Games (Games), and Industrial and Scientific (Science). The processed statistics are reported in Table~\ref{tab:dataset_statistics}. Office contains 223,309 users, 77,552 items, and 1,800,878 interactions. Games contains 94,763 users, 25,613 items, and 814,586 interactions. Science contains 50,986 users, 25,849 items, and 412,947 interactions. Their average sequence lengths are 8.06, 8.60, and 8.10, respectively. The sparsity is computed as \(1 - \#\mathrm{Interactions}/(\#\mathrm{Users}\times\#\mathrm{Items})\). We adopt the standard leave-last-out data split, using the last and second-to-last items of each user sequence for testing and validation, respectively. Memory labels are assigned after data splitting using only training transitions, with the current user's contributions excluded for all splits. Validation and test targets are queried only for offline labeling and are never added to the reference index. Following MemGen-GR, we apply 5-core filtering and report Recall@\(K\) and NDCG@\(K\) for \(K\in\{5,10,20,50\}\). The checkpoint with the highest validation NDCG@10 is used for testing.

\begin{table}[!h]
\centering
\caption{Statistics of the processed Amazon Reviews 2023 datasets.}
\label{tab:dataset_statistics}
\resizebox{0.82\textwidth}{!}{%
\begin{tabular}{cccccc}
\toprule
Dataset & \#Users & \#Items & \#Interactions & Avg. Length & Sparsity \\
\midrule
Office Products & 223,309 & 77,552 & 1,800,878 & 8.06 & 99.99\% \\
Video Games & 94,763 & 25,613 & 814,586 & 8.60 & 99.97\% \\
Industrial and Scientific & 50,986 & 25,849 & 412,947 & 8.10 & 99.97\% \\
\bottomrule
\end{tabular}%
}
\end{table}

\subsection{Baselines}
\label{app:baselines}

\begin{itemize}[leftmargin=*]
\item \textbf{ID-based Recommendation.}
SASRec~\citep{2018-sasrec} models the user's historical behavior sequence using a self-attention mechanism for next-item prediction. Bert4Rec~\citep{2019-bert4rec} adopts a bidirectional Transformer with masked item prediction to learn sequential user preferences. FDSA~\citep{2019-fdsa} separately models item transitions and feature transitions to capture both sequential and side signals. S3Rec~\citep{2020-s3rec} introduces self-supervised pre-training objectives to enhance sequential recommendation. CL4SRec~\citep{2022-cl4srec} applies contrastive learning to sequential recommendation by augmenting user behavior sequences.
\item \textbf{Generative Recommendation.}
HSTU~\citep{2024-hstu} designs a hierarchical sequential transduction architecture to model behavior sequences for GR models. RPG~\citep{2025-rpg} reformulates sequential recommendation as a generative retrieval process to improve item generation.
\item \textbf{Backbones.}
TIGER~\citep{2023-tiger} uses semantic item identifiers and a generative sequence-to-sequence framework for next-item recommendation. LETTER~\citep{2024-letter} enhances generative recommendation by learning transferable item representations for sequential user preference modeling. CARE~\citep{2026-care} incorporates collaborative and semantic signals into generative recommendation to improve sequential item generation. LatentR3~\citep{2026-latentr3} models user preferences in a latent generative space to support robust sequential recommendation.
\end{itemize}

\subsection{Implementation Details}
\label{app:implementation}

All models are implemented with MemGen-GR~\citep{2026-memgengr}. For a fair comparison, we adopt lightweight Transformer configurations for both GR and ID-based methods. Specifically, the four GR backbones in the main experiments employ an encoder-decoder architecture with a two-layer encoder and a two-layer decoder. Table~\ref{tab:main_results} reports the performance under this standard setting, followed by a detailed analysis of the main experimental observations. We encode item text using sentence-t5-base~\citep{2022-sentence-t5} and reduce the 768-dimensional embeddings to 32 dimensions with PCA~\citep{2025-irllrec}. TIGER, CARE, and LatentR3 use three residual-quantization codebooks of size 256 and append a collision token, yielding four-token semantic IDs. LETTER retains its own identifier module with the same number and size of codebooks. In the main experiments, all four backbones use a lightweight T5~\citep{2023-tiger} with two encoder and decoder layers, hidden size 128, feed-forward size 1,024, six attention heads, and dropout 0.1. The maximum history length and beam size are both 50. Detailed baseline implementations, including architectures, attention masks, model-specific objectives, and training procedures, are provided in our code.

Following the general setting~\citep{2026-memgengr, 2025-rpg, 2023-tiger}, we train the backbones with AdamW~\citep{2019-adamw} using a learning rate of \(10^{-3}\), weight decay 0.05, train/validation/test batch sizes of 512/256/256, and gradient clipping at 1.0. Training lasts at most 300 epochs, with validation every four epochs, early-stopping patience 20, and random seed 2026. For MemOPSD, the backbone trained on the complete training set serves as the initial student, while its same-architecture counterpart trained exclusively on memory samples serves as the memory-specialized teacher. The backbone objective is retained on all training samples, with additional on-policy distillation applied only to memory samples. We train for at most 30 epochs with patience 3, no warm-up, and learning rate \(2\times10^{-5}\). The backbone loss coefficient, distillation temperature $\tau$, and rollout temperature $T_s$ are 1, 1.0, and 0.7, respectively. The distillation weight $\lambda$ and rollout count $R$ are selected on the validation set, with the selected values reported in Table~\ref{tab:best_hyperparameters}. Their sensitivity is analyzed in Figs.~\ref{fig:opd_weight} and~\ref{fig:num_rollout}.

\begin{table}[!h]
\centering
\caption{Hyperparameters for MemOPSD on three datasets.}
\label{tab:best_hyperparameters}
\resizebox{0.75\textwidth}{!}{%
\begin{tabular}{ccccccc}
\toprule
\multirow{2}{*}{Backbone}
& \multicolumn{2}{c}{Industrial and Scientific}
& \multicolumn{2}{c}{Video Games}
& \multicolumn{2}{c}{Office Products} \\
\cmidrule(lr){2-3}
\cmidrule(lr){4-5}
\cmidrule(lr){6-7}
& weight $\lambda$ & rollouts $R$ & weight $\lambda$ & rollouts $R$ & weight $\lambda$ & rollouts $R$ \\
\midrule
TIGER    & 0.1 & 4 & 0.3 & 2 & 0.1 & 1 \\
LETTER   & 0.1 & 2 & 0.3 & 1 & 0.1 & 1 \\
CARE     & 0.1 & 4 & 0.3 & 4 & 0.1 & 1 \\
LatentR3 & 0.2 & 1 & 0.3 & 4 & 0.2 & 2 \\
\bottomrule
\end{tabular}%
}
\end{table}

\section{Extension of the main experiment}
\label{app:additional_experiments}

\subsection{Memory and Generalization Performance}
\label{app:memory_enhancement}
As shown in Table~\ref{tab:memory_test}, MemOPSD improves Memory and Overall NDCG@10 across all four backbones and three datasets. For TIGER, Memory NDCG@10 increases from 0.2063 to 0.2241, from 0.1853 to 0.2085, and from 0.2595 to 0.2742, yielding relative gains of 8.63\%, 12.52\%, and 5.66\% on Industrial and Scientific, Video Games, and Office Products, respectively. Generalization performance improves across all four backbones on Industrial and Scientific. On Video Games, it improves for LETTER and LatentR3, remains unchanged for TIGER at the reported precision, and decreases for CARE. On Office Products, it increases by 2.27\% for TIGER, remains unchanged for LETTER at the reported precision, and decreases by 2.21\% and 3.68\% for CARE and LatentR3, respectively. These results suggest that memory enhancement can involve a trade-off with generalization performance in some settings. \textbf{Overall, MemOPSD consistently improves memory and overall performance, while its effects on generalization vary across datasets and backbones.}

\begin{table}[!h]
\centering
\caption{Statistics of the processed test sets.}
\label{tab:memory_test_dataset}
\resizebox{0.8\textwidth}{!}{%
\begin{tabular}{ccccccc}
\toprule
\multirow{2}{*}{Category} & \multicolumn{2}{c}{Industrial and Scientific} & \multicolumn{2}{c}{Video Games} & \multicolumn{2}{c}{Office Products} \\
\cmidrule(lr){2-3} \cmidrule(lr){4-5} \cmidrule(lr){6-7}
& \#Instances & Ratio & \#Instances & Ratio & \#Instances & Ratio \\
\midrule
Memory & 2,031 & 3.98\% & 13,599 & 14.35\% & 9,904 & 4.44\% \\
Generalization & 48,954 & 96.02\% & 81,163 & 85.65\% & 213,404 & 95.56\% \\
\bottomrule
\end{tabular}%
}
\end{table}

\begin{table}[!h]
\centering
\caption{Overall, Memory, and Generalization NDCG@10 on the three datasets.}
\label{tab:memory_test}
\resizebox{\textwidth}{!}{%
\begin{tabular}{ccccccccccccc}
\toprule
\multirow{2}{*}{Model}
& \multicolumn{4}{c}{Industrial and Scientific}
& \multicolumn{4}{c}{Video Games}
& \multicolumn{4}{c}{Office Products} \\
\cmidrule(lr){2-5}
\cmidrule(lr){6-9}
\cmidrule(lr){10-13}
& Overall & Memory & General & M/G & Overall & Memory & General & M/G & Overall & Memory & General & M/G \\
\midrule
SASRec & 0.0201 & 0.2461 & 0.0107 & 23.00$\times$ & 0.0437 & 0.1940 & 0.0185 & 10.49$\times$ & 0.0188 & 0.2382 & 0.0086 & 27.70$\times$ \\
\midrule
TIGER & 0.0224 & 0.2063 & 0.0148 & 13.94$\times$ & 0.0452 & 0.1853 & 0.0217 & 8.54$\times$ & 0.0241 & 0.2595 & 0.0132 & 19.66$\times$ \\
\rowcolor{green!10}\textbf{+ MemOPSD} & 0.0232 & 0.2241 & 0.0149 & 15.04$\times$ & 0.0485 & 0.2085 & 0.0217 & 9.61$\times$ & 0.0251 & 0.2742 & 0.0135 & 20.31$\times$ \\
\midrule
LETTER & 0.0225 & 0.2117 & 0.0147 & 14.40$\times$ & 0.0448 & 0.1847 & 0.0214 & 8.63$\times$ & 0.0246 & 0.2614 & 0.0136 & 19.22$\times$ \\
\rowcolor{green!10}\textbf{+ MemOPSD} & 0.0236 & 0.2230 & 0.0153 & 14.58$\times$ & 0.0480 & 0.1971 & 0.0230 & 8.57$\times$ & 0.0252 & 0.2751 & 0.0136 & 20.23$\times$ \\
\midrule
CARE & 0.0228 & 0.2163 & 0.0148 & 14.61$\times$ & 0.0478 & 0.1971 & 0.0228 & 8.64$\times$ & 0.0250 & 0.2700 & 0.0136 & 19.85$\times$ \\
\rowcolor{green!10}\textbf{+ MemOPSD} & 0.0240 & 0.2340 & 0.0153 & 15.29$\times$ & 0.0493 & 0.2095 & 0.0225 & 9.31$\times$ & 0.0255 & 0.2892 & 0.0133 & 21.74$\times$ \\
\midrule
LatentR3 & 0.0224 & 0.2157 & 0.0144 & 14.98$\times$ & 0.0456 & 0.1851 & 0.0222 & 8.34$\times$ & 0.0248 & 0.2665 & 0.0136 & 19.60$\times$ \\
\rowcolor{green!10}\textbf{+ MemOPSD} & 0.0238 & 0.2282 & 0.0153 & 14.92$\times$ & 0.0490 & 0.2058 & 0.0227 & 9.07$\times$ & 0.0256 & 0.2957 & 0.0131 & 22.57$\times$ \\
\bottomrule
\end{tabular}%
}
\footnotesize
M/G denotes the ratio of Memory to Generalization performance.
\end{table}

\subsection{Scaling study}
\label{app:scaling}
Table~\ref{tab:scaling} examines how model capacity affects the four backbones and their MemOPSD-enhanced variants. Increasing the encoder and decoder depths generally improves recommendation performance, but the gains are neither monotonic nor uniform across datasets. The 4.6M configuration is often more effective on Industrial and Scientific and Video Games, whereas the 9.1M configuration tends to perform best on Office Products. Further increasing the depth can instead lead to saturation or slight degradation, as observed for LETTER and LatentR3 on Industrial and Scientific and for LatentR3 on Video Games. Nevertheless, when comparing the best score across the two larger configurations with the 2.4M setting, the MemOPSD-enhanced variants improve on most dataset--metric combinations. More importantly, at matched model sizes, MemOPSD generally outperforms its corresponding backbone, indicating that its improvements cannot be attributed solely to an increased parameter count. \textbf{Overall, MemOPSD remains effective across the evaluated model sizes, while increasing model capacity does not consistently improve performance across datasets and backbones.}

\begin{table}[!h]
\centering
\caption{Scaling study on three Amazon Reviews 2023 datasets.}
\label{tab:scaling}
\resizebox{\textwidth}{!}{%
\begin{tabular}{cccccccccccccc}
\toprule
\multirow{2}{*}{Model} & \multirow{2}{*}{Size} & \multicolumn{4}{c}{Industrial and Scientific} & \multicolumn{4}{c}{Video Games} & \multicolumn{4}{c}{Office Products} \\
\cmidrule(lr){3-6} \cmidrule(lr){7-10} \cmidrule(lr){11-14}
& & R@5 & R@10 & N@5 & N@10 & R@5 & R@10 & N@5 & N@10 & R@5 & R@10 & N@5 & N@10 \\
\midrule
\rowcolor{red!8}\cellcolor{white}\multirow{3}{*}{TIGER}
& \cellcolor{white}2.4M & 0.0265 & 0.0429 & 0.0172 & 0.0224 & 0.0532 & 0.0860 & 0.0346 & 0.0452 & 0.0288 & 0.0419 & 0.0199 & 0.0241 \\
& 4.6M & \cellcolor{green!10}0.0286 & \cellcolor{green!10}0.0440 & \cellcolor{green!10}0.0185 & \cellcolor{green!10}0.0235 & 0.0554 & 0.0871 & \cellcolor{green!10}0.0362 & 0.0464 & 0.0315 & 0.0456 & 0.0218 & 0.0263 \\
& 9.1M & 0.0257 & 0.0426 & 0.0164 & 0.0218 & \cellcolor{green!10}0.0556 & \cellcolor{green!10}0.0879 & 0.0360 & \cellcolor{green!10}0.0464 & \cellcolor{green!10}0.0317 & \cellcolor{green!10}0.0457 & \cellcolor{green!10}0.0221 & \cellcolor{green!10}0.0266 \\
\rowcolor{green!10}\multicolumn{2}{c}{\cellcolor{white}Improv. (\%)} & +7.92\% & +2.56\% & +7.56\% & +4.91\% & +4.51\% & +2.21\% & +4.62\% & +2.65\% & +10.07\% & +9.07\% & +11.06\% & +10.37\% \\
\cmidrule{2-14}
\rowcolor{red!8}\cellcolor{white}\multirow{3}{*}{MemOPSD}
& \cellcolor{white}2.4M & 0.0285 & 0.0441 & 0.0183 & 0.0232 & 0.0579 & 0.0915 & 0.0377 & 0.0485 & 0.0299 & 0.0432 & 0.0208 & 0.0251 \\
& 4.6M & \cellcolor{green!10}0.0290 & \cellcolor{green!10}0.0465 & \cellcolor{green!10}0.0190 & \cellcolor{green!10}0.0246 & \cellcolor{green!10}0.0600 & \cellcolor{green!10}0.0926 & \cellcolor{green!10}0.0390 & \cellcolor{green!10}0.0495 & 0.0317 & 0.0461 & 0.0219 & 0.0266 \\
& 9.1M & 0.0281 & 0.0440 & 0.0180 & 0.0231 & 0.0572 & 0.0901 & 0.0370 & 0.0476 & \cellcolor{green!10}0.0323 & \cellcolor{green!10}0.0463 & \cellcolor{green!10}0.0226 & \cellcolor{green!10}0.0271 \\
\rowcolor{green!10}\multicolumn{2}{c}{\cellcolor{white}Improv. (\%)} & +1.75\% & +5.44\% & +3.83\% & +6.03\% & +3.63\% & +1.20\% & +3.45\% & +2.06\% & +8.03\% & +7.18\% & +8.65\% & +7.97\% \\
\midrule
\rowcolor{red!8}\cellcolor{white}\multirow{3}{*}{LETTER}
& \cellcolor{white}2.4M & 0.0274 & 0.0423 & 0.0177 & 0.0225 & 0.0534 & 0.0839 & 0.0350 & 0.0448 & 0.0292 & 0.0427 & 0.0203 & 0.0246 \\
& 4.6M & \cellcolor{yellow!20}0.0267 & \cellcolor{green!10}0.0424 & \cellcolor{yellow!20}0.0175 & \cellcolor{green!10}0.0225 & 0.0519 & 0.0833 & 0.0338 & 0.0439 & \cellcolor{green!10}0.0314 & \cellcolor{green!10}0.0456 & \cellcolor{green!10}0.0219 & \cellcolor{green!10}0.0264 \\
& 9.1M & 0.0259 & 0.0420 & 0.0167 & 0.0219 & \cellcolor{green!10}0.0550 & \cellcolor{green!10}0.0864 & \cellcolor{green!10}0.0359 & \cellcolor{green!10}0.0460 & 0.0314 & 0.0453 & 0.0219 & 0.0264 \\
\rowcolor{green!10}\multicolumn{2}{c}{\cellcolor{white}Improv. (\%)} & \cellcolor{yellow!20}-2.55\% & +0.24\% & \cellcolor{yellow!20}-1.13\% & 0.00\% & +3.00\% & +2.98\% & +2.57\% & +2.68\% & +7.53\% & +6.79\% & +7.88\% & +7.32\% \\
\cmidrule{2-14}
\rowcolor{red!8}\cellcolor{white}\multirow{3}{*}{MemOPSD}
& \cellcolor{white}2.4M & 0.0287 & 0.0441 & 0.0186 & 0.0236 & 0.0578 & 0.0895 & 0.0377 & 0.0480 & 0.0301 & 0.0433 & 0.0209 & 0.0252 \\
& 4.6M & \cellcolor{green!10}0.0290 & \cellcolor{green!10}0.0465 & \cellcolor{green!10}0.0190 & \cellcolor{green!10}0.0246 & 0.0554 & 0.0881 & 0.0364 & 0.0469 & 0.0315 & 0.0457 & 0.0219 & 0.0266 \\
& 9.1M & 0.0272 & 0.0439 & 0.0173 & 0.0227 & \cellcolor{green!10}0.0586 & \cellcolor{green!10}0.0907 & \cellcolor{green!10}0.0384 & \cellcolor{green!10}0.0487 & \cellcolor{green!10}0.0323 & \cellcolor{green!10}0.0462 & \cellcolor{green!10}0.0225 & \cellcolor{green!10}0.0271 \\
\rowcolor{green!10}\multicolumn{2}{c}{\cellcolor{white}Improv. (\%)} & +1.05\% & +5.44\% & +2.15\% & +4.24\% & +1.38\% & +1.34\% & +1.86\% & +1.46\% & +7.31\% & +6.70\% & +7.66\% & +7.54\% \\
\midrule
\rowcolor{red!8}\cellcolor{white}\multirow{3}{*}{CARE}
& \cellcolor{white}2.4M & 0.0273 & 0.0426 & 0.0179 & 0.0228 & 0.0572 & 0.0894 & 0.0375 & 0.0478 & 0.0300 & 0.0433 & 0.0207 & 0.0250 \\
& 4.6M & \cellcolor{green!10}0.0281 & \cellcolor{green!10}0.0443 & \cellcolor{green!10}0.0183 & \cellcolor{green!10}0.0235 & \cellcolor{green!10}0.0572 & \cellcolor{green!10}0.0896 & \cellcolor{green!10}0.0375 & \cellcolor{green!10}0.0479 & 0.0316 & 0.0461 & 0.0221 & 0.0267 \\
& 9.1M & 0.0272 & 0.0435 & 0.0178 & 0.0230 & 0.0571 & 0.0884 & 0.0373 & 0.0473 & \cellcolor{green!10}0.0325 & \cellcolor{green!10}0.0470 & \cellcolor{green!10}0.0226 & \cellcolor{green!10}0.0273 \\
\rowcolor{green!10}\multicolumn{2}{c}{\cellcolor{white}Improv. (\%)} & +2.93\% & +3.99\% & +2.23\% & +3.07\% & 0.00\% & +0.22\% & 0.00\% & +0.21\% & +8.33\% & +8.55\% & +9.18\% & +9.20\% \\
\cmidrule{2-14}
\rowcolor{red!8}\cellcolor{white}\multirow{3}{*}{MemOPSD}
& \cellcolor{white}2.4M & 0.0285 & 0.0451 & 0.0187 & 0.0240 & 0.0588 & 0.0918 & 0.0388 & 0.0493 & 0.0306 & 0.0439 & 0.0213 & 0.0255 \\
& 4.6M & \cellcolor{green!10}0.0294 & 0.0457 & 0.0192 & 0.0244 & \cellcolor{green!10}0.0618 & \cellcolor{green!10}0.0955 & \cellcolor{green!10}0.0406 & \cellcolor{green!10}0.0514 & 0.0318 & 0.0461 & 0.0221 & 0.0267 \\
& 9.1M & 0.0291 & \cellcolor{green!10}0.0466 & \cellcolor{green!10}0.0197 & \cellcolor{green!10}0.0247 & 0.0610 & 0.0946 & 0.0401 & 0.0509 & \cellcolor{green!10}0.0332 & \cellcolor{green!10}0.0481 & \cellcolor{green!10}0.0232 & \cellcolor{green!10}0.0280 \\
\rowcolor{green!10}\multicolumn{2}{c}{\cellcolor{white}Improv. (\%)} & +3.16\% & +3.33\% & +5.35\% & +2.92\% & +5.10\% & +4.03\% & +4.64\% & +4.26\% & +8.50\% & +9.57\% & +8.92\% & +9.80\% \\
\midrule
\rowcolor{red!8}\cellcolor{white}\multirow{3}{*}{LatentR3}
& \cellcolor{white}2.4M & 0.0274 & 0.0423 & 0.0176 & 0.0224 & 0.0547 & 0.0868 & 0.0353 & 0.0456 & 0.0299 & 0.0432 & 0.0205 & 0.0248 \\
& 4.6M & 0.0266 & \cellcolor{green!10}0.0432 & 0.0174 & \cellcolor{green!10}0.0227 & \cellcolor{green!10}0.0561 & \cellcolor{green!10}0.0888 & \cellcolor{green!10}0.0365 & \cellcolor{green!10}0.0471 & 0.0314 & \cellcolor{green!10}0.0461 & 0.0218 & \cellcolor{green!10}0.0266 \\
& 9.1M & \cellcolor{yellow!20}0.0269 & 0.0425 & \cellcolor{yellow!20}0.0175 & 0.0225 & 0.0514 & 0.0814 & 0.0331 & 0.0428 & \cellcolor{green!10}0.0317 & 0.0455 & \cellcolor{green!10}0.0220 & 0.0265 \\
\rowcolor{green!10}\multicolumn{2}{c}{\cellcolor{white}Improv. (\%)} & \cellcolor{yellow!20}-1.82\% & +2.13\% & \cellcolor{yellow!20}-0.57\% & +1.34\% & +2.56\% & +2.30\% & +3.40\% & +3.29\% & +6.02\% & +6.71\% & +7.32\% & +7.26\% \\
\cmidrule{2-14}
\rowcolor{red!8}\cellcolor{white}\multirow{3}{*}{MemOPSD}
& \cellcolor{white}2.4M & 0.0285 & 0.0446 & 0.0186 & 0.0238 & 0.0591 & 0.0916 & 0.0385 & 0.0490 & 0.0307 & 0.0441 & 0.0213 & 0.0256 \\
& 4.6M & \cellcolor{yellow!20}0.0279 & \cellcolor{green!10}0.0447 & \cellcolor{yellow!20}0.0182 & \cellcolor{yellow!20}0.0236 & \cellcolor{green!10}0.0604 & \cellcolor{green!10}0.0936 & \cellcolor{green!10}0.0397 & \cellcolor{green!10}0.0504 & 0.0318 & 0.0456 & 0.0222 & 0.0266 \\
& 9.1M & 0.0278 & 0.0445 & 0.0179 & 0.0232 & 0.0567 & 0.0891 & 0.0369 & 0.0473 & \cellcolor{green!10}0.0329 & \cellcolor{green!10}0.0473 & \cellcolor{green!10}0.0231 & \cellcolor{green!10}0.0277 \\
\rowcolor{green!10}\multicolumn{2}{c}{\cellcolor{white}Improv. (\%)} & \cellcolor{yellow!20}-2.11\% & +0.22\% & \cellcolor{yellow!20}-2.15\% & \cellcolor{yellow!20}-0.84\% & +2.20\% & +2.18\% & +3.12\% & +2.86\% & +7.17\% & +7.26\% & +8.45\% & +8.20\% \\
\bottomrule
\end{tabular}%
}
\footnotesize Red rows denote the 2.4M baselines, green highlights indicate improvements or ties, and yellow highlights indicate performance degradation. The 2.4M configuration uses a Transformer~\citep{2017-transformer} with a two-layer encoder and a two-layer decoder; the 4.6M configuration doubles both depths to four layers, and the 9.1M configuration doubles them again to eight layers. Improv. reports the relative change from the 2.4M setting to the best score across the two larger configurations for each metric.
\end{table}

\subsection{Ablation of Distillation Configurations}
\label{app:distillation_configurations}

We conduct further ablation experiments to examine teacher training data, supervision scope, loss normalization, and teacher guidance versus additional memory CE supervision. All configurations retain the original backbone objective on all training samples:
\begin{itemize}[leftmargin=*]
    \item \textbf{Group A:} Trains the teacher on all samples and applies distillation to all samples, averaging the distillation loss over the full batch.
    \item \textbf{Group B:} Trains the teacher on all samples and applies distillation only to memory samples, averaging the distillation loss over memory samples.
    \item \textbf{Group C:} Trains the teacher only on memory samples and applies distillation to all samples, averaging the distillation loss over the full batch.
    \item \textbf{Group D:} Uses the same teacher as Group C but restricts distillation to memory samples while retaining the full-batch denominator.
    \item \textbf{Group E:} Replaces teacher-guided distillation with additional ground-truth CE supervision on memory samples, averaging the additional loss over memory samples.
    \item \textbf{Group F (MemOPSD):} Trains the teacher only on memory samples and applies distillation only to memory samples, averaging the distillation loss over memory samples.
\end{itemize}

Table~\ref{tab:teacher_scope_ablation} compares these six configurations using TIGER as the backbone. Groups A and B yield limited and inconsistent improvements over TIGER, whereas Groups C, D, and F improve both Overall and Memory performance across all three datasets. Group F achieves the highest Overall and Memory scores in both NDCG@10 and Recall@10.

Comparing Groups C and D examines the effect of restricting distillation to memory samples while retaining the full-batch denominator. Group D improves Generalization performance on all three datasets and improves Overall and Memory performance on Industrial and Scientific and Video Games, but slightly reduces the latter two on Office Products. Thus, restricting distillation scope alone does not uniformly improve recommendation performance. Comparing Groups D and F further examines normalization: averaging over memory samples improves Overall NDCG@10 by 0.87\%, 1.25\%, and 3.29\% on the three datasets, respectively, with consistent improvements in Memory performance. These results indicate that both supervision scope.

Group E tests whether additional supervision on memory samples can account for the improvements without teacher guidance. Group F outperforms Group E in both Overall and Memory performance across all datasets and both metrics, with Overall NDCG@10 gains of 7.41\%, 4.53\%, and 8.19\%, respectively. This comparison supports the benefit of teacher-guided on-policy distillation beyond the evaluated memory CE reweighting baseline.

Nevertheless, Group F does not uniformly maximize Generalization performance. On Video Games, Group E achieves the highest Generalization NDCG@10, whereas Group D achieves the highest Generalization Recall@10. Compared with Group D, Group F increases Memory NDCG@10 from 0.1988 to 0.2085 but decreases Generalization NDCG@10 from 0.0226 to 0.0217. On Office Products, Group F achieves the highest Generalization NDCG@10, but its Generalization Recall@10 is slightly lower than that of Group D.

\textbf{Overall, MemOPSD achieves the strongest overall and memory performance among the evaluated configurations, with gains beyond additional memory CE supervision, while generalization trade-offs remain dependent on the dataset and metric.}

\begin{table*}[!h]
\centering
\caption{Ablation of distillation configurations on three Amazon Reviews 2023 datasets.}
\label{tab:teacher_scope_ablation}
\resizebox{0.85\textwidth}{!}{%
\begin{tabular}{ccccccccccc}
\toprule
\multirow{2}{*}{Metric}
& \multirow{2}{*}{Method}
& \multicolumn{3}{c}{Industrial and Scientific}
& \multicolumn{3}{c}{Video Games}
& \multicolumn{3}{c}{Office Products} \\
\cmidrule(lr){3-5}
\cmidrule(lr){6-8}
\cmidrule(lr){9-11}
& & Overall & Memory & General & Overall & Memory & General & Overall & Memory & General \\
\midrule
\multirow{7}{*}{NDCG@10}
& TIGER   & 0.0224 & 0.2063 & 0.0148 & 0.0452 & 0.1853 & 0.0217 & 0.0241 & 0.2595 & 0.0132 \\
& Group A & 0.0220 & 0.2055 & 0.0144 & 0.0455 & 0.1861 & 0.0219 & 0.0242 & 0.2585 & 0.0134 \\
& Group B & 0.0219 & 0.2048 & 0.0143 & 0.0451 & 0.1843 & 0.0218 & 0.0242 & 0.2578 & 0.0133 \\
& Group C & 0.0228 & 0.2212 & 0.0146 & 0.0470 & 0.1933 & 0.0225 & 0.0244 & 0.2700 & 0.0130 \\
& Group D & 0.0230 & 0.2213 & 0.0148 & 0.0479 & 0.1988 & 0.0226 & 0.0243 & 0.2603 & 0.0134 \\
& Group E & 0.0216 & 0.2102 & 0.0138 & 0.0464 & 0.1878 & \cellcolor{green!10}\textbf{0.0227} & 0.0232 & 0.2576 & 0.0123 \\
& Group F & \cellcolor{green!10}\textbf{0.0232} & \cellcolor{green!10}\textbf{0.2241} & \cellcolor{green!10}\textbf{0.0149} & \cellcolor{green!10}\textbf{0.0485} & \cellcolor{green!10}\textbf{0.2085} & 0.0217 & \cellcolor{green!10}\textbf{0.0251} & \cellcolor{green!10}\textbf{0.2742} & \cellcolor{green!10}\textbf{0.0135} \\
\midrule
\multirow{7}{*}{Recall@10}
& TIGER   & 0.0429 & 0.3486 & 0.0302 & 0.0860 & 0.3386 & 0.0437 & 0.0419 & 0.4039 & 0.0252 \\
& Group A & 0.0422 & 0.3494 & 0.0295 & 0.0873 & 0.3372 & 0.0454 & 0.0420 & 0.4031 & 0.0252 \\
& Group B & 0.0420 & 0.3479 & 0.0293 & 0.0865 & 0.3367 & 0.0446 & 0.0419 & 0.4030 & 0.0252 \\
& Group C & 0.0433 & 0.3647 & 0.0300 & 0.0893 & 0.3452 & 0.0464 & 0.0424 & 0.4223 & 0.0248 \\
& Group D & 0.0437 & 0.3663 & 0.0303 & 0.0905 & 0.3530 & \cellcolor{green!10}\textbf{0.0466} & 0.0421 & 0.4067 & 0.0252 \\
& Group E & 0.0414 & 0.3467 & 0.0287 & 0.0877 & 0.3437 & 0.0448 & 0.0409 & 0.4040 & 0.0240 \\
& Group F & \cellcolor{green!10}\textbf{0.0441} & \cellcolor{green!10}\textbf{0.3767} & \cellcolor{green!10}\textbf{0.0303} & \cellcolor{green!10}\textbf{0.0915} & \cellcolor{green!10}\textbf{0.3677} & 0.0452 & \cellcolor{green!10}\textbf{0.0432} & \cellcolor{green!10}\textbf{0.4296} & \cellcolor{green!10}\textbf{0.0252} \\
\bottomrule
\end{tabular}%
}
\end{table*}

\subsection{Ablation of Language Model Backbones}
\label{app:language_backbones}
Table~\ref{tab:llm_backbone} compares TIGER and its MemOPSD-enhanced variant using four language model families, with five configurations ranging from 270M to 1.7B parameters. MemOPSD improves all reported Recall and NDCG metrics across the five configurations and three datasets, with relative NDCG@10 gains ranging from 2.43\% to 5.58\%. For Qwen3-1.7B, NDCG@10 increases from 0.0233 to 0.0246, from 0.0470 to 0.0491, and from 0.0253 to 0.0262 on Industrial and Scientific, Video Games, and Office Products, respectively. Increasing Qwen3 from 0.6B to 1.7B improves both TIGER and its MemOPSD-enhanced variant across all reported metrics. However, a larger parameter count does not consistently lead to better performance across model families. For example, Gemma3-270M outperforms BitCPM4-1B across all reported metrics in both settings, despite its smaller parameter count. Some language model configurations nevertheless underperform standard TIGER in Table~\ref{tab:main_results}. We use mixed-precision training to accelerate fine-tuning. \textbf{Overall, MemOPSD consistently improves performance across the evaluated language model families and parameter scales.}

\begin{table*}[!h]
\centering
\caption{Performance comparison of different language model backbones on three datasets.}
\label{tab:llm_backbone}
\resizebox{\textwidth}{!}{%
\begin{tabular}{ccccccccccccccc}
\toprule
\multirow{2}{*}{Backbone} & \multirow{2}{*}{Size} & \multirow{2}{*}{Method} & \multicolumn{4}{c}{Industrial and Scientific} & \multicolumn{4}{c}{Video Games} & \multicolumn{4}{c}{Office Products} \\
\cmidrule(lr){4-7}
\cmidrule(lr){8-11}
\cmidrule(lr){12-15}
& & & R@5 & R@10 & N@5 & N@10 & R@5 & R@10 & N@5 & N@10 & R@5 & R@10 & N@5 & N@10 \\
\midrule
\multirow{4}{*}{Qwen3}
& \multirow{2}{*}{0.6B\textsuperscript{1}}
& TIGER & 0.0250 & 0.0408 & 0.0163 & 0.0214 & 0.0501 & 0.0809 & 0.0327 & 0.0427 & 0.0274 & 0.0397 & 0.0188 & 0.0227 \\
& & +MemOPSD & 0.0268 & 0.0410 & 0.0172 & 0.0220 & 0.0529 & 0.0840 & 0.0350 & 0.0446 & 0.0284 & 0.0409 & 0.0197 & 0.0237 \\
& \multirow{2}{*}{1.7B\textsuperscript{2}}
& TIGER & 0.0276 & 0.0450 & 0.0181 & 0.0233 & 0.0558 & 0.0891 & 0.0360 & 0.0470 & 0.0302 & 0.0436 & 0.0208 & 0.0253 \\
& & +MemOPSD & 0.0284 & 0.0459 & 0.0190 & 0.0246 & 0.0574 & 0.0916 & 0.0382 & 0.0491 & 0.0310 & 0.0449 & 0.0216 & 0.0262 \\
\midrule
\multirow{2}{*}{MiniCPM4}
& \multirow{2}{*}{0.5B\textsuperscript{3}}
& TIGER & 0.0243 & 0.0396 & 0.0157 & 0.0206 & 0.0487 & 0.0783 & 0.0316 & 0.0418 & 0.0266 & 0.0383 & 0.0181 & 0.0220 \\
& & +MemOPSD & 0.0260 & 0.0398 & 0.0167 & 0.0211 & 0.0517 & 0.0808 & 0.0337 & 0.0433 & 0.0272 & 0.0397 & 0.0190 & 0.0231 \\
\midrule
\multirow{2}{*}{BitCPM4}
& \multirow{2}{*}{1B\textsuperscript{4}}
& TIGER & 0.0238 & 0.0388 & 0.0156 & 0.0201 & 0.0478 & 0.0771 & 0.0311 & 0.0407 & 0.0261 & 0.0376 & 0.0180 & 0.0218 \\
& & +MemOPSD & 0.0256 & 0.0389 & 0.0164 & 0.0209 & 0.0505 & 0.0808 & 0.0333 & 0.0426 & 0.0268 & 0.0388 & 0.0189 & 0.0228 \\
\midrule
\multirow{2}{*}{Gemma3}
& \multirow{2}{*}{270M\textsuperscript{5}}
& TIGER & 0.0269 & 0.0438 & 0.0175 & 0.0228 & 0.0541 & 0.0877 & 0.0352 & 0.0461 & 0.0294 & 0.0426 & 0.0203 & 0.0247 \\
& & +MemOPSD & 0.0287 & 0.0447 & 0.0185 & 0.0238 & 0.0570 & 0.0902 & 0.0378 & 0.0486 & 0.0306 & 0.0439 & 0.0211 & 0.0257 \\
\bottomrule
\end{tabular}%
}
\begin{minipage}{\textwidth}
\footnotesize
\raggedright
\textsuperscript{1} Qwen3-0.6B:
\url{https://huggingface.co/Qwen/Qwen3-0.6B}. \\
\textsuperscript{2} Qwen3-1.7B:
\url{https://huggingface.co/Qwen/Qwen3-1.7B}. \\
\textsuperscript{3} MiniCPM4-0.5B:
\url{https://huggingface.co/openbmb/MiniCPM4-0.5B}.\\
\textsuperscript{4} BitCPM4-1B:
\url{https://huggingface.co/openbmb/BitCPM4-1B}.\\
\textsuperscript{5} Gemma3-270M:
\url{https://huggingface.co/google/gemma-3-270m}.
\end{minipage}
\end{table*}

\subsection{Case Study: Gradient Analysis}
\label{app:conflict_case}

\paragraph{Experimental setup.}
We examine TIGER-based MemOPSD on Industrial and Scientific, Video Games, and Office Products, using the cross-user transition criterion to distinguish memory and generalization instances. During post-training, we probe the gradient directions associated with the two subsets. Let $\mathbf{g}_{M}$ and $\mathbf{g}_{G}$ denote their gradients over the same probed parameter set. We measure their directional agreement by:
\begin{equation}
c=\frac{\mathbf{g}_{M}^{\top}\mathbf{g}_{G}}
{\|\mathbf{g}_{M}\|_2\|\mathbf{g}_{G}\|_2},
\end{equation}
where $c<0$ indicates conflicting directions.

\paragraph{Reading the figure.}
The horizontal axis indicates normalized progress through the observed training interval. In the upper panels, each point represents a gradient probe: red points indicate negative cosine similarity, and blue points indicate nonnegative similarity. The horizontal dotted line marks zero, while the dark curve shows the rolling mean, with window sizes of 5, 5, and 13 probes, respectively. The lower panels show rolling conflict rates, with the reported M--G conflict rates annotated in each panel. The horizontal dashed lines mark the separately reported average conflict rates.

\begin{figure}[t]
\centering
\includegraphics[width=\textwidth]{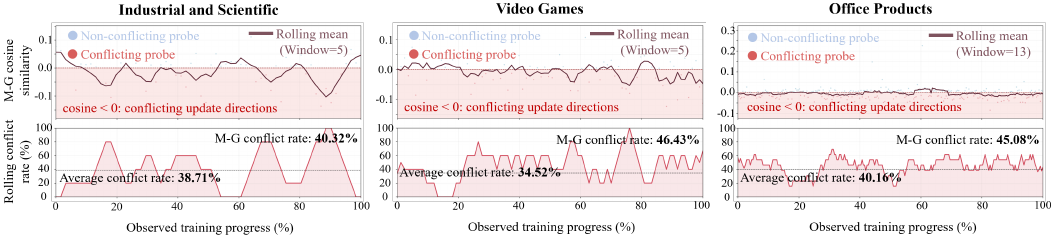}
\caption{\textbf{Gradient conflict during MemOPSD post-training.}}
\label{fig:memopsd_gradient_conflict}
\end{figure}

\paragraph{Observed behavior.}
Fig.~\ref{fig:memopsd_gradient_conflict} presents gradient conflict diagnostics during MemOPSD post-training, with M--G conflict rates of 40.32\%, 46.43\%, and 45.08\% on Industrial and Scientific, Video Games, and Office Products, respectively. Compared with the TIGER results in Fig.~\ref{fig:intro}, the conflict rate decreases from 50.99\% to 46.43\% on Video Games and from 51.89\% to 45.08\% on Office Products, corresponding to reductions of 4.56 and 6.81 percentage points. Meanwhile, Table~\ref{tab:memory_test} shows that Overall NDCG@10 improves from 0.0452 to 0.0485 and from 0.0241 to 0.0251 on these two datasets, respectively. Memory performance also improves, while generalization performance remains unchanged at the reported precision on Video Games and increases on Office Products. These comparisons suggest that MemOPSD improves recommendation performance alongside a reduction in the M--G gradient conflict observed in Fig.~\ref{fig:intro}.

\paragraph{Our hypothesis.}
We hypothesize that selective memory specialization and transfer helps incorporate recurring interaction knowledge while limiting interference with generalization learning. The memory-specialized teacher provides additional supervision only to memory samples, avoiding direct imposition of its distribution on generalization samples, while the backbone objective remains active on both subsets. On-policy SID self-distillation further supplies teacher guidance at student-generated prefixes, which may help the student learn useful memory-related updates under its current generation behavior. Together, these mechanisms may contribute to a more compatible combination of memory and generalization updates.

Nevertheless, the observed reductions do not establish that lower conflict causes the performance gains. Conflict frequency measures directional disagreement but does not capture gradient magnitudes or the resulting changes in item rankings. Moreover, conflicts remain frequent, indicating that selective supervision does not eliminate interference in the shared parameter space.

\textbf{Overall, this case provides empirical evidence that MemOPSD can improve overall and memory recommendation performance alongside reduced M--G gradient conflict, while largely preserving generalization performance.}

\end{document}